\RequirePackage{fix-cm}
\documentclass[smallextended,natbib]{svjour3}
\smartqed
\usepackage[T1]{fontenc}
\usepackage[utf8]{inputenc}
\usepackage{mathptmx}
\usepackage{courier}
\usepackage{graphicx}
\usepackage{amssymb}
\usepackage{booktabs}
\usepackage{tabularx}
\usepackage{array}
\usepackage{ragged2e}
\usepackage{makecell}
\usepackage{listings}
\usepackage{xcolor}
\usepackage[final]{microtype}
\PassOptionsToPackage{spaces}{url}
\usepackage{xurl}
\usepackage{placeins}
\usepackage{float}
\usepackage[hidelinks]{hyperref}

\newcolumntype{L}{>{\RaggedRight\arraybackslash}X}
\newcolumntype{P}[1]{>{\RaggedRight\arraybackslash}p{#1}}

\journalname{Empirical Software Engineering}
\makeatletter
\def\makeheadbox{{\hbox to0pt{\vbox{\baselineskip=10dd\hrule\hbox to\hsize{\vrule\kern3pt\vbox{\kern3pt
\hbox{\bfseries Preprint}
\hbox{Submitted to Empirical Software Engineering, December 21, 2026}
\kern3pt}\hfil\kern3pt\vrule}\hrule}\hss}}}
\makeatother

\begin{document}

\title{Same Advisory, Different Answer: Encoding Equivalence Failures in OSV Vulnerability Consumers}
\titlerunning{Same Advisory, Different Answer}

\author{Chaitanya Vilas Garware}
\authorrunning{C. V. Garware}

\institute{C. V. Garware \at
  Independent Researcher, Newnan, GA, USA\\
  \email{chaitanyagarware7@gmail.com}\\
  ORCID: 0009-0004-8770-8825}

\date{}

\maketitle

\begin{abstract}
Two layouts of one vulnerability advisory can describe the same affected releases yet lead a dependency auditor to propose different upgrades. This paper studies the effect on a frozen export of 26,952 Python Package Index (PyPI) advisories in the Open Source Vulnerabilities (OSV) format. It derives seven layout rewrites from the OSV schema, executes five of them against three pinned tools, and keeps three outputs apart: advisory membership, extracted fixed versions and upgrade decisions. In OSV-Scanner 2.5.1's offline mode, reordering ranges changed the advisory set for 87 of 41,117 releases from 325 packages, adding 98 release--advisory pairs. pip-audit 2.10.1's optional OSV backend omitted declared fixed versions for 1,907 of 13,685 eligible advisory--package pairs, and regrouping intervals changed nine of 15 controlled decisions from four selected advisories. On the five records tested, uv 0.13.7 kept every declared fixed version; only display order and repetition varied. A separate replay started from the advisory--package pairs with omitted fixes and took one release from each interval with an eligible release. Restoring the omitted versions in every returned advisory changed 1,741 of 5,647 decisions, and restoring them only in the selected advisory gave a different decision from restoring them everywhere in 1,555 of the 5,647. Outside TensorFlow, 385 of 816 skips became proposals for listed, non-yanked final releases. In a control sample whose selected advisory pip-audit parses completely, the full restoration still changed 69 of 511 decisions. The replay measures proposals under a fixed configuration and does not estimate effects on installations.
\keywords{Dependency management \and Metamorphic testing \and Open source software \and Software composition analysis \and Software supply chains \and Vulnerability databases}
\end{abstract}

\section{Introduction}\label{sec:I}

Wagtail 7.0.8 is a release of the Wagtail content-management framework that the Python Package Index (PyPI) listed when this study took its snapshot. The GitHub Security Advisory (GHSA) GHSA-3vrh-m9w7-v94f, ``Improper restriction handling on Pages admin API'' (alias CVE-2026-55468 in the Common Vulnerabilities and Exposures (CVE) list), covers it. The snapshot's copy of that record, written in the Open Source Vulnerabilities (OSV) format \citep{openssf2026osvschema}, describes the affected versions as four \texttt{affected} entries for the same package, one per release line, each holding one interval and one fixed version: below 7.0.9; from 7.1 below 7.3.4; from 7.4 below 7.4.3; and from 8.0rc1 below 8.0rc2. In a controlled dry run with Wagtail 7.0.8 installed, in which a stand-in service returns only this advisory, and only for versions that the specification places in it, pip-audit 2.10.1 \citep{pipaudit2026}, auditing against its optional OSV service (the default is PyPI's own service), proposes upgrading to 8.0rc2, a release candidate of the next major version.

\begin{figure}[tbp]
\centering
\includegraphics[width=\textwidth]{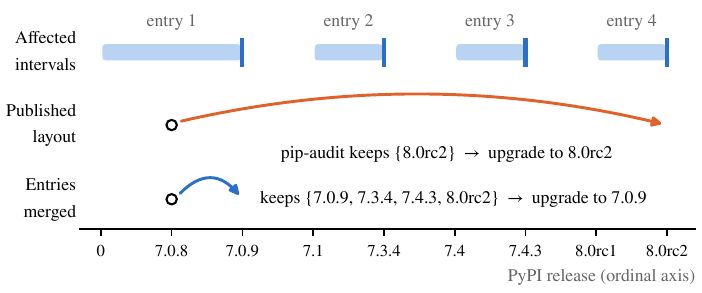}
\caption{Wagtail 7.0.8 under the published four-entry layout of GHSA-3vrh-m9w7-v94f and after merging the entries into one. Both layouts declare the same affected intervals and the same four fixed versions. In a controlled dry run with membership answered from the frozen data, pip-audit 2.10.1 keeps one fixed version from the published layout and proposes 8.0rc2; after merging it keeps all four and proposes 7.0.9. The horizontal axis orders PyPI releases; its spacing is not proportional to version distance. AI-assisted plot (Claude Opus 5.5; Section~\ref*{sec:IV-F})}
\label{fig:1}
\end{figure}

The OSV schema also allows the same versions to be written as one entry whose single range holds all four intervals. Membership in an advisory is a union over entries and ranges, so the two layouts place exactly the same versions in the advisory, and they declare the same four fixed versions. Merging the entries into one, with their versions lists combined and nothing else changed, moves pip-audit's proposal to 7.0.9, a patch release on the installed line (Table~\ref{tab:1} and Fig.~\ref{fig:1}).
\begin{table}[tbp]
\caption{Wagtail 7.0.8 under two equivalent layouts of GHSA-3vrh-m9w7-v94f (pip-audit 2.10.1, controlled dry run; membership answered from the frozen advisory data)}
\label{tab:1}
\footnotesize
\begin{tabularx}{\textwidth}{@{}P{3.4cm}LL@{}}
\toprule
 & \textbf{Published layout} & \textbf{Entries merged}\\
\midrule
\texttt{affected} entries for wagtail & 4, one interval each & 1, one range holding the same 4 intervals\\
Fixed versions the record declares & 7.0.9, 7.3.4, 7.4.3, 8.0rc2 & The same four\\
Fixed versions in pip-audit's report & 8.0rc2 & 7.0.9, 7.3.4, 7.4.3, 8.0rc2\\
Membership queries made by the resolver & 7.0.8 affected; 8.0rc2 not affected & 7.0.8 affected; 7.0.9 not affected\\
Proposal & Upgrade to 8.0rc2 & Upgrade to 7.0.9\\
\bottomrule
\end{tabularx}
\end{table}

Only the grouping of intervals changed. The pip-audit build and its resolver, the record's identifiers, text and other fields, and the membership answer at any version that both runs query stayed the same; the two runs query different candidates (Table~\ref{tab:1}). Those answers came from an evaluator of the specification's membership rule, not from a live service (Section~\ref{sec:IV}); a later check found that the live osv.dev service agreed on membership in this advisory at all three versions (Section~\ref{sec:IX-A}). The cause is in pip-audit's parser, which for each matching entry replaces, rather than extends, the list of fixed versions collected so far (Section~\ref{sec:VII-A}). With four entries, only the last entry's 8.0rc2 survives.

Wagtail is one of 15 controlled comparisons, built from four records and 11 installed releases. The four records were picked by hand, in an earlier tool kit, as examples of the two main producers' layouts: two GitHub records that spread a package's fixes over several entries (Wagtail and Plone) and two Python Packaging Authority (PyPA) records that keep them in one multi-interval range (Django and JupyterLab). For each record, one installed release that PyPI listed was taken from each affected interval. No record of why these four advisories were chosen survives. Nine of the 15 comparisons changed the decision, seven to a different release and two to a skip (Section~\ref{sec:VII-B}). Because the comparisons share four records and were chosen to exhibit the layouts, 9 of 15 shows that the effect exists and that its direction depends on which layout is the published one. It does not estimate how often decisions change.

Measuring how often requires a frame chosen independently of outcomes. Section~\ref{sec:VII-D} uses one defined by what pip-audit's parser does to its input: the advisory/package pairs for which the parser omits at least one declared fixed version, 1,907 pairs from 1,110 GitHub advisories in the snapshot \citep{osvdev2026export}, of which 1,844 remain after the exclusions accounted for in Table~\ref{tab:flow}. Each interval with an eligible release contributes one witness, chosen by the release preferences of Section~\ref{sec:VII-D}. pip-audit's own parser, auditor and resolver were replayed in process with one intervention: the dropped fixed versions were restored in every record the resolver sees. Across all 5,647 witnesses the intervention changed 1,741 decisions (30.8\%). TensorFlow's three distributions supply 3,782 of those witnesses but only 97 of the 1,219 distinct installed releases, so the two strata are also reported apart. Outside TensorFlow the intervention changed 982 of 1,865 decisions (52.7\%), counted per witness; counted once per distinct installed release, 597 of 1,122 (53.2\%); with every package weighted equally, 42.8\%. These rates describe a designed frame with one witness per interval. They are not a share of installations.

Restoring the fixed versions only in the advisory whose interval supplies the witness changed 205 of the 1,865 decisions (11.0\%). Each of those 205 also changed when every record was restored, and 777 changed only then. The difference between 205 and 982 comes from pip-audit's resolver, which combines every advisory that applies. For each one it takes the earliest fixed version above the installed release, moves to the largest of those, and queries again. A record other than the one under examination can therefore move the decision. For hydra-core 1.3.3, a control witness drawn for GHSA-2cp2-2r3c-7p7r, which pip-audit parses completely, four advisories apply. Another of them, GHSA-c3wx-c55w-pxjq, declares fixes 1.3.6 and 1.4.0.dev9 in two entries, and pip-audit keeps only 1.4.0.dev9. As published, the resolver jumps to 1.4.0.dev9, finds three advisories there, and proposes the pre-release 1.4.0rc3. With every record's fixes restored, it moves to 1.3.6 and proposes 1.3.8. A test that examines one advisory at a time cannot see this.

The same snapshot exposes a failure at an earlier layer in a second consumer. In offline mode, OSV-Scanner 2.5.1 \citep{osvscanner2026} stops reading an affected entry at the first range that is neither \texttt{ECOSYSTEM} nor \texttt{SEMVER}. PyPA's records put a \texttt{GIT} range before the \texttt{ECOSYSTEM} range in the same entry. For any release that the record's explicit \texttt{versions} list does not enumerate, the scanner therefore never evaluates the ecosystem range. Moving that range first, a reordering that preserves affected-version membership under the specification, added an advisory at 87 of the 41,117 releases scanned (0.21\%), in 98 release--advisory pairs from 16 advisories and 13 packages (Section~\ref{sec:VI}). Here the membership answer itself does not conform to the specification. A third consumer, uv 0.13.7 \citep{uv2026}, kept every declared fixed version under seven variants drawn from five relation families, tested on five records; it differed only in the order and repetition of what it displays (Section~\ref{sec:VIII}).

The two defects are crossed. Each is triggered by one producer's layout and does not appear under the other's: OSV-Scanner's early exit fires only on PyPA's entries, which carry a \texttt{GIT} range, and pip-audit loses fixed versions only on GitHub's split entries (Section~\ref{sec:XI-A}). Both have been confirmed upstream. osv-scalibr removed the early exit on December 6, 2026, and a pip-audit maintainer acknowledged the parser behaviour as a bug in issue \#1146 \citep{pipaudit2026issue1146}; the ethics and disclosure statement gives the details. The headline numbers rest only on the specification and on each tool's own pinned code: the membership finding is a departure from the specification's rule, and the fix-loss count and the replay are outputs of pip-audit's parser and resolver on the frozen corpus. None of them depends on whether the affected releases are vulnerable. That separate question is examined only by an exploratory source check (S1, Section~\ref{sec:VI-D}), which an AI assistant performed without blinding; the author has checked one of its mappings, and the blinded human adjudication in the project's protocol has not been run (Section~\ref{sec:IX-C}). S1 bears on how serious the missed advisories are, not on whether they were missed.

The paper makes three contributions.
\begin{enumerate}
\item \textbf{A separation of what a layout may change.} The specification defines one output, membership. The fixed versions a record declares are a second output, defined by the record's events but not by any membership rule. An upgrade decision is a third, defined by a consumer's policy. For seven rewriting relations, five of them executed here, Section~\ref{sec:III} states which outputs each must preserve, the precondition under which it applies, the observable to compare, and a condition that invalidates the comparison. A difference is then classified as a specification violation (membership), a loss of declared information (the fix set), a policy-dependent consequence (the decision) or a presentation difference (order and repetition).
\item \textbf{Measurements on three pinned consumers over one frozen corpus}, at the layer each owns, with negative results reported alongside positive ones (Sections~\ref{sec:V}--\ref{sec:VIII}).
\item \textbf{A replay design for decision-level consequences} of a parser defect, in a frame defined by the parser's input and not by any outcome, with witness-choice, weighting and package-composition sensitivity, and an artifact whose offline re-runs, one of them by the author on his own computer, reproduce E2's and E4's result files byte for byte (Sections~\ref{sec:IV} and \ref{sec:VII-D}).
\end{enumerate}

Differential testing \citep{mckeeman1998differential} runs several implementations on the same input and reports disagreements. It needs no oracle, but a disagreement does not say which implementation is wrong, and agreement can conceal a defect shared by implementations that copy one another; osv-detector's matcher, at the commit read for this study, contained the same early exit as OSV-Scanner's (Section~\ref{sec:VI-A}). The relations here take the expected answer from the specification, so one consumer can be tested against itself, and each difference is assigned to the output and the clause it breaks. They also hold an advisory's content fixed, which separates encoding from the accuracy of the content, the subject of most studies of vulnerability data (Section~\ref{sec:X}).

The closest prior reports concern pip-audit. FaultMaven pull request \#2367 \citep{faultmaven2026pr2367}, merged on October 27, 2026, traced missing stable fixed versions for litellm to pip-audit 2.10.1's OSV client, which reassigns rather than extends the fixed-version list for each affected entry, and pointed to the source line that does so. depfresh pull request \#1 \citep{depfresh2026pr1} derives upgrade targets from full OSV records and PyPI releases instead. The mechanism of Section~\ref{sec:VII-A} is therefore not new, and this paper claims no priority for it. What it adds is a count, on a frozen corpus, of how often the loss occurs, and a measurement of how it changes a package's proposal through other records and later queries. Comparisons of composition-analysis tools \citep{imtiaz2021comparative,zhao2023sca} established that such tools disagree widely and attributed the disagreement to their databases, dependency detection and reachability analysis. Within each comparison here, both arms run the same consumer on the same records apart from the rewrite or the restored fixed versions, so none of those factors applies.

Section~\ref{sec:II} describes OSV records and the consumers. Section~\ref{sec:III} derives the relations and their contracts. Section~\ref{sec:IV} gives the design and the provenance of every input. Sections~\ref{sec:V}--\ref{sec:VIII} report the census and the three consumers. Section~\ref{sec:IX} sets out where the evidence ends, Section~\ref{sec:X} places the work, and Section~\ref{sec:XI} gives recommendations.

\section{Background}\label{sec:II}

\subsection{What an OSV Record Says}\label{sec:II-A}

An OSV record carries an \texttt{affected} array. Each entry names a package by ecosystem and name and describes affected versions in two ways. \texttt{ranges} is a list of typed ranges, each a list of \texttt{introduced}, \texttt{fixed}, \texttt{last\_affected} or \texttt{limit} events. \texttt{versions} is an explicit list of affected version strings. Range types are \texttt{ECOSYSTEM} (the package manager's own ordering, which for PyPI is Python Enhancement Proposal (PEP) 440 \citep{pep440}), \texttt{SEMVER}, and \texttt{GIT}, whose events are commit hashes in a named repository. A \texttt{database\_specific} object may hold producer-defined keys.

Fig.~\ref{fig:2} shows the smallest record used in this paper. It is synthetic and has the layout of a PyPA record: one entry with a \texttt{GIT} range followed by an \texttt{ECOSYSTEM} range, plus a \texttt{versions} list. Under the specification, versions 1.0 and 1.5 are affected and 2.0 is not.
\begin{figure}[tbp]
\centering
\begin{minipage}{0.92\textwidth}
\begin{lstlisting}
{"id": "TEST-1", "modified": "2026-11-16T00:00:00Z",
 "affected": [{
   "package": {"ecosystem": "PyPI", "name": "example"},
   "ranges": [
     {"type": "GIT", "repo": "https://example.org/r.git",
      "events": [{"introduced": "0"}, {"fixed": "<commit>"}]},
     {"type": "ECOSYSTEM",
      "events": [{"introduced": "0"}, {"fixed": "2.0"}]}],
   "versions": ["1.0"]}]}
\end{lstlisting}
\end{minipage}
\caption{A minimal record in the PyPA layout. The listing is schematic: it is abbreviated and \texttt{<commit>} stands for a hash, so it is not a runnable fixture}
\label{fig:2}
\end{figure}

\subsection{Who Writes PyPI Advisories}\label{sec:II-B}

Two producers account for nearly all PyPI records that are not malware reports, and they lay out a multi-branch fix differently (Table~\ref{tab:2}). osv.dev aggregates both feeds into one export \citep{osvdev2026export}, enumerates affected releases into \texttt{versions} when it ingests a record, and, for entries that carry a \texttt{GIT} range, adds repository tags to the same list.
\begin{table}[tbp]
\caption{Producers of non-withdrawn PyPI records in the snapshot}
\label{tab:2}
\footnotesize
\begin{tabularx}{\textwidth}{@{}P{3.9cm}rL@{}}
\toprule
\textbf{Producer (identifier prefix)} & \textbf{Records} & \textbf{Typical layout of a multi-branch fix}\\
\midrule
PyPA Python Advisory Database \citep{pypa2026advisorydb} (\texttt{PYSEC-}) & 7,632 & One entry: a \texttt{GIT} range, then one \texttt{ECOSYSTEM} range holding several introduced/fixed intervals\\
GitHub Advisory Database (\texttt{GHSA-}) & 6,633 & One entry per vulnerable interval, each with its own \texttt{ECOSYSTEM} range and \texttt{fixed} event\\
Open Source Security Foundation (OpenSSF) malicious-packages (\texttt{MAL-}) & 12,034 & Excluded by choice: malware reports (5 carry an \texttt{ECOSYSTEM} \texttt{fixed} event)\\
Other (\texttt{OSV-} prefix) & 11 & \texttt{GIT} ranges only, no \texttt{ECOSYSTEM} range\\
\bottomrule
\end{tabularx}
\end{table}

\subsection{What a Consumer Does With a Record}\label{sec:II-C}

A dependency auditor works in four layers. An encoding change can matter at one layer and vanish at the next, so the layers are kept apart throughout.
\begin{itemize}
\item \textbf{L1, parse.} Read the record, and reject or tolerate unusual fields.
\item \textbf{L2, membership.} Decide which advisories apply to an installed version.
\item \textbf{L3, fix extraction.} Collect candidate fixed versions from each applicable advisory.
\item \textbf{L4, decision.} Choose one upgrade target, or skip, often after querying the database again for each candidate.
\end{itemize}

The three consumers divide these layers differently. OSV-Scanner in offline mode owns L2: it evaluates records from a local copy of the database with the \texttt{osvlocal} matcher of osv-scalibr \citep{osvscalibr2026}. pip-audit delegates L2 to the osv.dev service and owns L3 and L4. Its resolver takes, for each applicable advisory, the earliest fixed version above the installed one, moves to the largest of those, and queries the database again at that candidate, repeating until no advisory applies. If any applicable advisory lists no fixed version above the current candidate, pip-audit skips the package. uv's experimental \texttt{uv audit} also delegates L2 and owns L3, which it displays but does not act on.

\section{What the Specification Guarantees}\label{sec:III}

\subsection{Membership, Declared Fixes and Policy}\label{sec:III-A}

The text used here is the OSV schema at commit \texttt{89db6a04}, which identifies itself as version 1.9.2 of October 13, 2026 \citep{openssf2026osvschema}. The 26,952 records in the snapshot declare \texttt{schema\_version} values from 1.7.3 to 1.9.2 (1.7.3 for 12,008 records, 1.9.0 for 7,401, 1.7.5 for 6,644, 1.9.2 for 694, 1.8.0 for 201 and 1.9.1 for 4), and the 16 advisories whose membership changes in Section~\ref{sec:VI} declare 1.7.3 (10) or 1.7.5 (6). The clauses that carry the argument below read the same in all six declared versions: the membership sentence, the event-order recommendation, the description of ranges as a compact form of a \texttt{versions} list, the one-entry-per-package guidance, and the reference pseudocode from \texttt{IsVulnerable} through \texttt{IncludedInRanges}, compared at the repository tags v1.7.3, v1.7.5, v1.8.0, v1.9.0 and v1.9.1. Its membership rule is one sentence: ``A version is considered affected if it lies within any one of the ranges or is listed in the versions list.'' Its reference pseudocode loops over every entry for the package and every range in the entry and returns true at the first range that contains the version. Nothing in the text gives meaning to the order of ranges in an entry or of entries in a record. Event order is recommended, not required (``While not required, it's also recommended to keep the \texttt{events} array sorted''), and the pseudocode sorts events before evaluating them. The text describes ranges as ``a kind of compact form of a larger \texttt{versions} list''.

The same document leaves producers several layouts for one set of affected versions. ``In most cases, there should be exactly one entry in the \texttt{affected} array per affected \texttt{package},'' but a separate entry with the same package ``may be needed''. From version 1.9.1 onwards the text adds two pieces of guidance that the older versions lack. For Git-level detail, ``it is recommended to use separate entries in the \texttt{affected} array'', and such an entry ``should use \textbf{no} \texttt{package} field''. When a \texttt{GIT} range shares an entry with a strict ecosystem, the \texttt{versions} list holds repository tags as well, and those tags ``cannot be relied upon to conform to any particular package manager's syntax.'' Every version from 1.7.3 on also restricts one range's events to either \texttt{fixed} or \texttt{last\_affected}, not both.

Three outputs follow, and only the first is defined by the specification.
\begin{itemize}
\item \textbf{Membership.} Aff(r, p, v) is the specification's answer to whether record r affects version v of package p, computed by the reference procedure.
\item \textbf{Declared fixed set.} Fix(r, p) is the set of versions that appear as \texttt{fixed} events in \texttt{ECOSYSTEM} ranges of r's entries for p. The specification defines what a \texttt{fixed} event means, so this set is fixed by the record. It does not say how a consumer should combine several fixed events, and no membership answer can reconstruct the set.
\item \textbf{Decision.} Dec(P, S, p, v) is the upgrade that a consumer policy P proposes for package p at installed version v, or a skip, when the consumer's membership queries are answered by the advisory source S. It is defined only by the policy. The source is part of the definition because a resolver may consult several records at several versions: a record whose own fixed versions are extracted completely can share a package with one that is not, and the decision at v can then change without any change to the first record (Section~\ref{sec:VII-D}).
\end{itemize}

Two records are S-equivalent for p when Aff agrees on every valid version string and every field outside \texttt{affected} is identical. They are R-equivalent at time t when Aff agrees on every release of p published by t. S-equivalence cannot expire; R-equivalence holds only for releases that exist when it is checked.

\subsection{Seven Relations}\label{sec:III-B}

Each relation rewrites a record without changing its meaning under the clauses above (Table~\ref{tab:3}). Both original and rewritten records must be valid under the schema. The decision columns of Tables~\ref{tab:3} and~\ref{tab:4} assume a deterministic policy whose only inputs are membership answers and fixed-version sets, with advisory identities, alias handling and the policy's environment held fixed; Section~\ref{sec:III-C} gives the argument. Versions are compared by value equality under the ecosystem's ordering, except inside \texttt{versions} lists, which the specification describes as strings; for those lists our evaluator uses exact string equality. Each row gives the clause that makes the rewrite meaning-preserving, the precondition under which it applies, the observables that must stay the same, and one condition under which a difference would not count against a consumer. The relations are metamorphic relations in the sense of \citep{segura2016survey,chen2018metamorphic}: input transformations with a known effect on the output, used where no oracle for the output exists.
\begin{table}[tbp]
\caption{Rewriting relations, their basis, and what each must preserve}
\label{tab:3}
\scriptsize
\setlength{\tabcolsep}{3pt}
\begin{tabularx}{\textwidth}{@{}p{0.5cm}LLLLL@{}}
\toprule
\textbf{Rel.} & \textbf{Rewrite} & \textbf{Basis in the specification} & \textbf{Precondition} & \textbf{Invariant observables} & \textbf{Invalidating condition}\\
\midrule
R1 & Permute \texttt{affected} entries & Membership loops over all entries for the package & None & Aff at every version; Fix as a set; decision & Entries match the queried name only after normalization, so name handling decides which apply (never occurs here: every PyPI name in the snapshot is in PEP 503 normal form \citep{pep503})\\
\addlinespace
R2 & Permute ranges in one entry & ``any one of the ranges''; the reference loop does not stop early & None & Aff; Fix; decision & The reader holds that an entry with a \texttt{GIT} range is evaluated through Git alone; the comparison then tests that reading, not conformance (Section~\ref{sec:IX-B})\\
\addlinespace
R3 & Shuffle events in a range & Evaluation sorts events; stored order is only recommended & No two events at one version & Aff; Fix; decision & An event is not a valid version of the ecosystem, so sorting is undefined (E4 excludes the 30 lossy and 9 control pairs of packages with such a record; 26 of E5's rewritten pairs fall outside the domain)\\
\addlinespace
R4 & Regroup intervals: several into one multi-interval range, one range into several ranges, or one entry into several entries & Membership is a union over ranges and entries & Same range type; intervals disjoint and not touching; no \texttt{limit} event; a merged range must not mix \texttt{fixed} and \texttt{last\_affected} events, which the schema forbids; range metadata preserved; entries identical apart from \texttt{ranges} and \texttt{versions}, whose lists are unioned when merged & Aff; Fix; decision & A \texttt{limit} event, which is scoped to its range, moves with an interval (none occurs in PyPI records)\\
\addlinespace
R5 & Replace ranges by the enumerated \texttt{versions} list, or the reverse & Ranges are ``a kind of compact form of a larger \texttt{versions} list'' & Enumeration complete over the releases that exist at time $t$; versions listed without a range kept & Aff, for releases published by $t$ only & Any release published after $t$; the equivalence has expired\\
\addlinespace
R6 & Add an unknown key under \nolinkurl{database_specific} & The field has no role in evaluation & Existing keys untouched & Aff; Fix; decision; L1 parse succeeds & The added key is one the pinned consumer documents or interprets; ``unknown'' is relative to that consumer\\
\addlinespace
R7 & Duplicate an entry (E5 and E6 duplicate every entry) & Union is idempotent & Exact copy & Aff; Fix as a set; decision & The copy is not byte-identical after serialization\\
\bottomrule
\end{tabularx}
\end{table}

Two neighbouring cases are left out of the invariance claims. Equivalent spellings of one version inside \texttt{versions} (PEP 440 treats \texttt{v4.1.0} and \texttt{4.1.0} as equal) are not settled by the specification, whose pseudocode compares with plain equality and which warns that repository tags need not follow the package manager's syntax. Spellings are measured in Section~\ref{sec:V}, but literal matching is not counted as a violation. Range types other than \texttt{ECOSYSTEM}, \texttt{SEMVER} and \texttt{GIT}, and \texttt{limit} events, do not occur in the PyPI records tested.

\subsection{Kinds of Difference}\label{sec:III-C}

The relations do not all preserve the same outputs, so a change is classified by the output it touches (Table~\ref{tab:4}).
\begin{table}[tbp]
\caption{What each relation must preserve}
\label{tab:4}
\footnotesize
\setlength{\tabcolsep}{4pt}
\begin{tabularx}{\textwidth}{@{}lLLLL@{}}
\toprule
\textbf{Rel.} & \textbf{Membership (defined by the specification)} & \textbf{Declared fixed set Fix($r$, $p$)} & \textbf{Order and multiplicity of declared fixes} & \textbf{Decision of a policy that reads only membership and Fix}\\
\midrule
R1 & Preserved & Preserved & Entry order changes & Preserved\\
R2 & Preserved & Preserved & Range order changes & Preserved\\
R3 & Preserved & Preserved & Event order changes & Preserved\\
R4 & Preserved & Preserved & Grouping and order change & Preserved\\
R5 & Preserved only for releases enumerated at $t$ & \textbf{Not preserved}: replacing ranges by a list removes every \texttt{fixed} event & --- & No requirement\\
R6 & Preserved & Preserved & Unchanged & Preserved\\
R7 & Preserved & Preserved as a set & The duplicated entry's fixes appear twice (every fix, when every entry is duplicated) & Preserved\\
\bottomrule
\end{tabularx}
\end{table}

A consumer commits a \textbf{specification violation} when its membership answer changes under a relation. It \textbf{loses declared information} when Fix(r, p) contains a version it does not extract. Under a relation that preserves Fix(r, p), any change in the extracted set breaks the contract derived above; the specification does not define extraction, so it is not a break of the text. Two extracted sets can differ without either containing the other, so a change between them shows non-invariance, and loss is read off by comparing each with Fix(r, p). Additions, extracted versions outside Fix(r, p), would be recorded separately; pip-audit's parser produced none in this corpus. A \textbf{policy-dependent consequence} is a change in the decision that follows from such a loss. Whether it occurs depends on the policy. Start two deterministic runs at the same installed version. If every query that either run reaches returns the same advisory identifiers with the same extracted fixed-version sets, both runs choose the same next candidate or the same terminal action at each step, so their traces are equal. pip-audit's resolver reads only membership and its extracted fix list, so if the extracted set equals Fix(r, p) for every record returned and membership is unchanged at every version the resolver queries, its decision cannot change, and every relation except R5 preserves both inputs. One equal membership answer is not enough: the condition must hold at every query the resolver reaches, which is why E4 restores fixed versions in all returned records as well as in the selected one. The argument concerns equal inputs. It does not imply that a broader correction keeps every change a narrower one makes; that the selected-record arm never changes a decision the all-record arm leaves alone (Section~\ref{sec:VII-D}) is an empirical result of this frame. A \textbf{presentation difference} is a change in order or multiplicity alone. R5 marks where invariance ends: two records can answer every membership question identically at a cutoff while one declares no fixed version at all, so a consumer that proposes upgrades from declared fixes may legitimately answer differently.

\section{Study Design}\label{sec:IV}

\subsection{Inputs and Their Provenance}\label{sec:IV-A}

Every result in Sections~\ref{sec:V}--\ref{sec:VIII} is computed from inputs that were fetched once, frozen and hashed (Table~\ref{tab:5}).
\begin{table}[tbp]
\caption{Inputs, how they were obtained, and how they are held}
\label{tab:5}
\footnotesize
\begin{tabularx}{\textwidth}{@{}P{2.9cm}LL@{}}
\toprule
\textbf{Input} & \textbf{Obtained} & \textbf{Held in the artifact as}\\
\midrule
Advisory snapshot: osv.dev PyPI export \citep{osvdev2026export} & Downloaded once, November 16, 2026 & 37,995,421 bytes, Secure Hash Algorithm 256 (SHA-256) \nolinkurl{6b73630d52e79c45ddc993de802dd5cda2f9042cec006b81f987b81a0345f32a}; 26,952 records with 26,952 distinct identifiers\\
\addlinespace
PyPI release histories & PyPI JavaScript Object Notation (JSON) application programming interface (API), November 18 and 19, 2026 & 539 registry pages, \nolinkurl{inputs/registry_pypi_json.zip}\\
\addlinespace
Release archives for the source check (Section~\ref{sec:VI-D}) & Downloaded from PyPI; each SHA-256 matched PyPI's digest & \nolinkurl{S1_archive_manifest.tsv} with uniform resource locator (URL) and hash; \nolinkurl{fetch_release_archives.py} retrieves and verifies them\\
\addlinespace
OSV-Scanner 2.5.1 & Official release binaries & Linux SHA-256 \texttt{f9f25499...}, Windows \texttt{25e42f5e...}\\
\addlinespace
pip-audit 2.10.1 & Source at commit \texttt{8894eb8} & \nolinkurl{pip-audit-8894eb8.tar.gz}\\
\addlinespace
uv 0.13.7 & Release build & Version pinned; not stored in the artifact\\
\addlinespace
Second advisory snapshot (Section~\ref{sec:VI-C}) & PyPA advisory-database source at commit \texttt{58e404c}, converted to OSV & Outputs only; the converted archive (SHA-256 \texttt{bf5ddc65...}) is not in the artifact\\
\bottomrule
\end{tabularx}
\end{table}

The newest \texttt{modified} timestamp in the snapshot, \nolinkurl{2026-11-16T22:55:50.099245928Z}, truncated to the whole second, 2026-11-16T22:55:50Z, is the study's cutoff. After 642 withdrawn records are removed, 26,310 records carry a PyPI entry (Table~\ref{tab:2}). Every experiment checks the snapshot's hash before it reads a record. A release exists at the cutoff when PyPI lists that exact release string with at least one file uploaded at or before the cutoff; a release deleted before retrieval cannot be told apart from one never published.

Apart from the live check reported in Section~\ref{sec:IX-A}, no result comes from the osv.dev service, live or recorded. pip-audit's service object was replaced in process by one that answers from the frozen snapshot, uv was served records by a loopback service on the same machine, and OSV-Scanner ran in offline mode against a local copy of the snapshot. The osv.dev API could not be reached from the execution environment; Section~\ref{sec:IX-A} reports a later check made through a browser. OSV-Scanner's online mode, which delegates membership to that service, was not run.

\subsection{Consumers}\label{sec:IV-B}

Table~\ref{tab:6} lists the pinned consumers. The matcher source of osv-detector \citep{osvdetector2026} (commit \texttt{98d5b2f}, November 12, 2026), an independent offline OSV scanner, was read but not built or run.
\begin{table}[tbp]
\caption{Consumers, pins, the layers each owns, and how each was driven}
\label{tab:6}
\footnotesize
\setlength{\tabcolsep}{4pt}
\begin{tabularx}{\textwidth}{@{}P{2.2cm}LP{2.1cm}L@{}}
\toprule
\textbf{Consumer} & \textbf{Version and pin} & \textbf{Layers owned} & \textbf{How driven}\\
\midrule
OSV-Scanner, offline \citep{osvscanner2026} & 2.5.1, commit \texttt{c84fa45}; osv-scalibr \texttt{23fa66ca} \citep{osvscalibr2026} & L1, L2 & \texttt{scan source -{}-offline -{}-format json} against a local copy of the snapshot\\
\addlinespace
pip-audit \citep{pipaudit2026}, OSV service & 2.10.1, commit \texttt{8894eb8}; \nolinkurl{_service/osv.py} blob \texttt{dde1d0b}; \texttt{-s osv} (the default service is PyPI's) & L1, L3, L4 (L2 delegated) & Command-line interface with its service object replaced in process (E3); parser, auditor and resolver called in process (E4)\\
\addlinespace
uv \citep{uv2026} & 0.13.7, \texttt{uv audit} (experimental) & L1, L3 for display (L2 delegated) & Loopback OSV service returning chosen records\\
\bottomrule
\end{tabularx}
\end{table}

\subsection{Experiments}\label{sec:IV-C}

Table~\ref{tab:7} lists the experiments, their units and the frame each one covers.
\begin{table}[tbp]
\caption{Experiments, units and frames}
\label{tab:7}
\scriptsize
\setlength{\tabcolsep}{3pt}
\begin{tabularx}{\textwidth}{@{}p{0.45cm}LLLL@{}}
\toprule
\textbf{ID} & \textbf{Question} & \textbf{Unit} & \textbf{Frame} & \textbf{Outcome}\\
\midrule
E1 & How often do real records use a layout a relation rewrites? & Advisory record & All 26,310 non-withdrawn PyPI records & Records per layout, by producer\\
\addlinespace
E2 & Does OSV-Scanner's offline membership survive R2? & (record, package, release) & Every PyPI release at the cutoff of every package with a record whose entry puts a non-\texttt{ECOSYSTEM} range before an \texttt{ECOSYSTEM} range & Advisory present in one arm and absent in the other\\
\addlinespace
E3 & Does pip-audit's decision survive R4? & (package, installed release, layout) & Four hand-picked records, 11 installed releases & Dry-run proposal or skip\\
\addlinespace
E4 & How often does restoring dropped fixed versions change pip-audit's decision? & Witness: one release per (record, package, affected interval) & All pairs the parser reads lossily, plus a seeded sample of pairs it reads completely & Decision with and without restoration\\
\addlinespace
E5 & Do the other relations change pip-audit's extracted fixes or OSV-Scanner's membership? & (record, package); (package, release) & Part A: every non-withdrawn, non-malware record. Part B: sampled releases of 149 packages & Extracted fix set; advisories reported\\
\addlinespace
E6 & Does uv's displayed fix list survive the tested relations? & (record, installed release, relation) & Six releases from five records & Set, order and multiplicity of displayed fixed versions\\
\addlinespace
S1 & Does the released code of releases E2 changes contain the advisory's fix? & (advisory, release) & The 20 E2 pairs whose ranges are bounded by a fix & Identified fix and the function it changes, present or absent\\
\bottomrule
\end{tabularx}
\end{table}

\subsection{Arms, Oracles and Controls}\label{sec:IV-D}

\textbf{E2} builds three offline databases: A, the snapshot unchanged; A2, an identical copy that serves as a placebo; and B, the snapshot after R2, which moves each entry's \texttt{ECOSYSTEM} and \texttt{SEMVER} ranges ahead of its other ranges while keeping every range object and every \texttt{versions} list byte-identical. Each release is queried once per arm. A static model of the scanner's control flow, written from its source, was fixed before the frozen run (Section~\ref{sec:VI-A}). The run passes only if the placebo matches A exactly, the model predicts every answer in both arms, and no advisory disappears under R2.

\textbf{E3} runs pip-audit's command-line interface in dry-run fix mode with the OSV service selected (\texttt{-s osv -{}-fix -{}-dry-run}). Its service object is replaced by one that returns the chosen record whenever the specification evaluator places the queried version in it, for the installed version and every candidate alike. Each record first runs in four control arms: the published bytes, the same bytes again, a re-serialization, and a normalized copy with every entry's \texttt{database\_specific} object removed. Each rewritten arm is then compared with the control arm that satisfies the relation's precondition (Section~\ref{sec:VII-B}).

\textbf{E4} calls pip-audit's own parser, auditor and resolver in process. It does not rewrite layouts: it restores omitted fixed versions with the membership model held fixed, so its rates measure the effect of that restoration in the replay, not how often naturally occurring layouts change decisions. For an installed version, the replay returns every frozen record that the specification evaluator places the version in, including at every candidate re-query. Four arms differ only in fix extraction: baseline, pip-audit's parse; selected-record, the fixed versions restored in the record that supplies the witness; parser-wide, the fixed versions restored in every record; and placebo, the parse reassigned to itself. Witnesses are registry releases, never advisory-listed strings. For each affected interval, the witness is the newest release that exists at the cutoff, lies in the interval and is matched by the record, preferring non-yanked final releases. Every distinct membership query any arm reaches is re-checked with OSV-Scanner, and the gate requires the scanner to agree with the static model of its own control flow on every query; differences between the evaluator and the scanner are counted separately. Package-cluster intervals resample packages with replacement, as many draws as there are packages and with TensorFlow's three distributions as one cluster; each of 2,000 replicates (seed 20261118) recomputes the share of changed witnesses as a ratio of sums, and the interval runs from the 2.5th to the 97.5th percentile. E4d repeats E4 with the oldest eligible release, and with a release chosen by hash, as each interval's witness.

No experiment installs or executes a package named in an advisory. Registry access is read-only, and the source check reads release archives without installing them.

\subsection{Repeatability}\label{sec:IV-E}

E2 and E4 were each re-run three times. The first two re-runs were made in the cloud environment used for the original runs. The first, in a new directory and virtual environment, fetched the PyPI release histories again; those are the pages now in the artifact. The second followed \texttt{REPRODUCE.md} from a copy of the artifact folder with network access blocked after the Python packages were installed. In both, E4's witness file, report and excluded-record list, and E2's 98 changed pairs, frame and registry data, were byte-identical to the cited files. The summary files differed only in run-specific fields: run time, input paths, the host's platform string, how registry pages were obtained, and the hashes of OSV-Scanner's raw output, which embeds the path of a temporary lockfile.

The third re-run was the author's. On December 20, 2026, he checked every file of the archived folder against its SHA-256 manifest and ran E4 and E2 on his laptop, in Ubuntu 24.04 under the Windows Subsystem for Linux (WSL2) with a GCC build of Python 3.13.18. He typed the commands of \texttt{REPRODUCE.md} himself and ran the artifact's comparison script. The same seven result files were byte-identical: E4's witness file, report and excluded-record list, and E2's changed pairs, model-mismatch list, probe list and release data. E2's summary and metadata files differed only in run-specific fields. E4's summary file differed in the six fields that had also differed in the cloud re-runs and in a seventh, the recorded interpreter build string, because the original run used a Clang build of the same Python version; the comparison script does not class that field as run-specific and so reports the file as different. No result field in it differs. Because the registry pages were read from the archived copies, this re-run checks the computation on frozen inputs, not the registry's later state. The comparison output and the author's observation log are archived beside the artifact (Table~\ref{tab:21}).

A standard-library script, \nolinkurl{regenerate_headlines.py}, recomputes the headline counts from the raw result rows; run on the author's laptop and in the cloud environment, it gave byte-identical output. E1, E3, E5, E6 and S1 were run once in their final form; E3's decisions also match those of an earlier tool kit's run (D1) on the same records.

Apart from the author's re-run, all of these runs, including the run of \nolinkurl{regenerate_headlines.py} on the author's laptop, were executed by an artificial intelligence (AI) assistant (Section~\ref{sec:IV-F}). Together they establish repeatability: the scripts are deterministic, the frozen inputs suffice, and the result files did not change between the two machines used. They are not independent verification, which requires a re-run by someone outside the study; no one outside it has re-run an experiment.

\subsection{Use of Generative AI Tools}\label{sec:IV-F}

This section describes the use of AI tools in the study, as the journal to which it was submitted asks; the AI Use Declaration at the end of the paper summarizes it.

\textbf{The author's contributions.} The author conceived the research question: whether consumers of OSV advisories give the same answer when a record is rewritten in a layout that the specification treats as equivalent. He decided to keep three outputs apart (which advisories apply to a release, which fixed versions a consumer extracts, and which upgrade it proposes), so that a failure at one stage would not be read as a failure at another. He designed E4's control sample of advisory--package pairs that pip-audit parses completely, so that decision changes caused by other records could be told apart from changes caused by the selected advisory. He chose the scope of the study, directed the work throughout and approved each revision. He is accountable for the content of this paper.

\textbf{AI-assisted programming and drafting.} OpenAI's ChatGPT (model 6.2 Astra) \citep{openai2026chatgpt} and Codex \citep{openai2026codex} wrote the tooling for the pilot runs and earlier replays (D1--D6, Appendix~\ref{app:F}). Working under the author's direction, Anthropic's Claude (Claude Opus 5.5) \citep{anthropic2026claude} wrote every script behind Sections~\ref{sec:V}--\ref{sec:VIII} and the appendices, including the source check and its MLflow follow-up (S1, S1b), the witness-choice runs (E4d, E4e) and the second-snapshot run; wrote the scripts that draw the figures (\nolinkurl{figs.py}, \nolinkurl{figs_rev.py}) from the artifact's result files and the paper's tables; drafted every section of the manuscript, including its tables, and converted it to that journal's format; and checked the references against primary sources. For the present revision the author requested AI-generated feedback on four drafts of December 20, 2026, written by an AI system and not by human referees; Claude recomputed from the artifact the quantities those reviews questioned, wrote the scripts in \nolinkurl{revision_2026-12-20.zip}, and drafted the resulting changes. The author wrote the patch in pull request \#1147 \citep{pipaudit2026pr1147} with AI assistance. After the journal submission, Claude (Claude Opus 5.6) drafted the changes in this preprint: the December 21 checks reported below, the updated status of osv-detector, and the heading of the first page.

\textbf{Original computation.} Claude executed every experiment and analysis in the study, including the two cloud re-runs of Section~\ref{sec:IV-E}; inspected the release archives in S1 and S1b; and queried the osv.dev API through the author's browser for the live check of Section~\ref{sec:IX-A}.

\textbf{Experiments re-run by the author.} On December 20, 2026, the author re-ran E2 and E4 on his own computer and reproduced their result files (Section~\ref{sec:IV-E}).

\textbf{Human verification.} On November 20, 2026, the author ran three checks of saved evidence, and on December 20, 2026, he traced one E4 decision and one E2 detection by hand (Appendix~\ref{app:E}). Both rounds, and his re-run, followed commands and step-by-step instructions written by Claude. He used ChatGPT to edit the language of his December 20 observation notes; the values and answers recorded there are his. On December 21, 2026, he read the submitted manuscript from start to finish.

\textbf{Literature.} The author read in full the five studies closest to this one \citep{imtiaz2021comparative,zhao2023sca,dietrich2023blindspots,mandl2026groundtruth,chen2025affected}; Claude checked every reference against its primary source. On December 21, 2026, the author checked the references himself. He opened the source of each of the 36 entries and compared its title, authors and publication details; he compared the figures, quotations and descriptions that this paper takes from other work with their sources; and he recorded the results in a check sheet. Claude prepared the sheet, with links and the results of its own comparison beside each entry.

\textbf{Outstanding.} No one outside the study has re-run an experiment, and no person other than the author has checked a result. The blinded human adjudication prescribed by the frozen protocol (Section~\ref{sec:IX-C}) has not taken place.

\section{How Often Real Records Use a Rewritable Layout (E1)}\label{sec:V}

\begin{figure}[tbp]
\centering
\includegraphics[width=\textwidth]{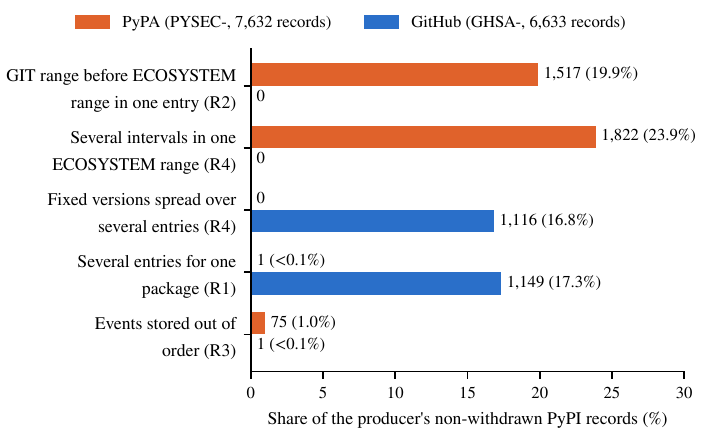}
\caption{Layouts that trigger a relation, as a share of each producer's non-withdrawn PyPI records (counts from Table~\ref{tab:8}). PyPA records carry the \texttt{GIT}-first and multi-interval layouts; GitHub records carry the split-entry layout. AI-assisted plot (Claude Opus 5.5; Section~\ref*{sec:IV-F})}
\label{fig:3}
\end{figure}

One PyPA record in three and one GitHub record in six use a layout on which a tested consumer's code path depends. Counting the three such layouts (a non-\texttt{ECOSYSTEM} range before an \texttt{ECOSYSTEM} range, a multi-interval \texttt{ECOSYSTEM} range, and several entries for one package), 2,508 of 7,632 PYSEC records (32.9\%) and 1,149 of 6,633 GHSA records (17.3\%) use at least one (Table~\ref{tab:8} and Fig.~\ref{fig:3}). The layouts divide by producer, and that division reappears in Sections~\ref{sec:VI} and \ref{sec:VII}: the PyPA layout is the one OSV-Scanner mishandles, and the GitHub layout is the one pip-audit mishandles.
\begin{table}[tbp]
\caption{Layouts in the snapshot's non-withdrawn records, by producer}
\label{tab:8}
\footnotesize
\begin{tabularx}{\textwidth}{@{}Lrr@{}}
\toprule
\textbf{Layout in the record (relation it triggers)} & \textbf{PYSEC (of 7,632)} & \textbf{GHSA (of 6,633)}\\
\midrule
A non-\texttt{ECOSYSTEM} range before an \texttt{ECOSYSTEM} range in one entry (R2) & \textbf{1,517 (19.9\%)} & 0\\
One \texttt{ECOSYSTEM} range with several affected intervals, i.e.\ two or more \texttt{introduced} events (R4) & 1,822 (23.9\%) & 0\\
Fixed versions for one package spread over several entries (R4) & 0 & \textbf{1,116 (16.8\%)}\\
Several entries for the same package (R1) & 1 & 1,149 (17.3\%)\\
Events stored out of order (R3) & 75 & 1\\
Repository tags with a \texttt{v} prefix in a PyPI \texttt{versions} list & 147 & 1\\
Other \texttt{versions} strings valid under PEP 440 but not in canonical form & 505 & 366\\
\texttt{versions} strings that are not PEP 440 versions & 118 & 83\\
\bottomrule
\end{tabularx}
\end{table}

Every \texttt{GIT} range in a PYSEC record sits in the same entry as, and before, its \texttt{ECOSYSTEM} range; the 1,517 records are exactly the PYSEC records that carry a \texttt{GIT} range. The only other \texttt{GIT} ranges in the snapshot are in the 11 OSV-prefixed records, which carry no \texttt{ECOSYSTEM} range. Of the 1,822 PYSEC records with several intervals in one range, 1,818 declare two or more fixed versions in it; three close an interval with \texttt{last\_affected} and one has a single \texttt{fixed} event. No PyPI record uses a \texttt{limit} event, and every PyPI package name is already in PEP 503 normal form \citep{pep503}, so name spelling plays no part in what follows.

The split-entry layout is also where pip-audit's parser loses information already present in published data. Of 13,685 advisory/package pairs that declare at least one parseable fixed version (6,992 GHSA and 6,693 PYSEC; malware records excluded), the pinned parser omits at least one declared fixed version for 1,907. All 1,907 are GHSA pairs, drawn from 1,110 advisories: 27.3\% of fix-bearing GHSA pairs and 13.9\% of all fix-bearing pairs. A further 10 pairs (7 GHSA, 3 PYSEC) fail to parse because a fixed version is not a PEP 440 version. Malware reports are left out by choice; five active MAL- records do carry an \texttt{ECOSYSTEM} \texttt{fixed} event, which is why the replay's index counts 13,690 fix-bearing pairs.

These counts describe the advisory corpus, not installations. They say how much of the input can reach a layout-sensitive code path. Sections~\ref{sec:VI} and \ref{sec:VII} measure what happens when it does.

\section{OSV-Scanner Offline: Membership Depends on Range Order (E2)}\label{sec:VI}

\subsection{Mechanism}\label{sec:VI-A}

\begin{figure}[tbp]
\centering
\includegraphics[width=\textwidth]{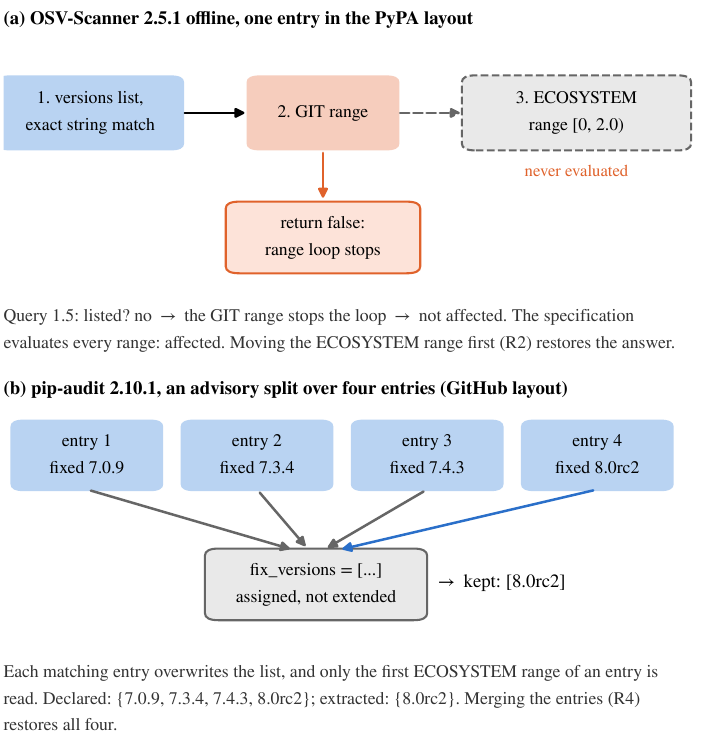}
\caption{How each consumer reads a record. (a)~OSV-Scanner's offline matcher checks the \texttt{versions} list by exact string, then iterates the ranges in stored order and returns false at the first range that is neither \texttt{ECOSYSTEM} nor \texttt{SEMVER}, so in the PyPA layout the ecosystem range is never evaluated (osv-scalibr \texttt{23fa66ca}, lines 100--111). (b)~pip-audit assigns, rather than extends, the fixed-version list for each matching entry and reads only the first \texttt{ECOSYSTEM} range of each, so only the last entry's fixes survive (\nolinkurl{pip_audit/_service/osv.py}, lines 130--150 at \texttt{8894eb8}). AI-assisted plot (Claude Opus 5.5; Section~\ref*{sec:IV-F})}
\label{fig:4}
\end{figure}

\texttt{IsAffected} in osv-scalibr's \texttt{osvlocal} matcher loops over every affected entry for the package. For each entry it first checks the \texttt{versions} list by exact string and then calls \nolinkurl{rangeAffectsVersion}, which iterates the ranges in stored order and returns false at the first range whose type is neither \texttt{ECOSYSTEM} nor \texttt{SEMVER} (osv-scalibr \texttt{23fa66ca}, \nolinkurl{enricher/vulnmatch/osvlocal/internal/vulns/vulnerability.go}, lines 100--111 \citep{osvscalibr2026}). In an entry laid out as [\texttt{GIT}, \texttt{ECOSYSTEM}], the ecosystem range is never evaluated, and membership comes from the \texttt{versions} list alone. Splitting the two ranges into separate entries restores the answer, because the outer loop still reaches the second entry. Fig.~\ref{fig:4}(a) shows the control flow.

The same lines are present on osv-scalibr's main branch as of November 18, 2026, and in OSV-Scanner v1.9.2 and v2.0.0 (\nolinkurl{internal/utility/vulns/vulnerability.go}). A nearly identical \texttt{affectsVersion} function appears in osv-detector \citep{osvdetector2026} (\nolinkurl{pkg/database/osv.go}), which was read but not run. The guided-remediation matcher in the same osv-scalibr repository, by contrast, skips a non-ecosystem range with \texttt{continue}, and the offline function's own doc comment says it checks ``any'' \texttt{ECOSYSTEM} or \texttt{SEMVER} range. At commit \texttt{23fa66ca}, no unit test of the offline matcher placed a \texttt{GIT} range before an \texttt{ECOSYSTEM} range. After this study's snapshot, osv-scalibr removed the early exit and added test cases that do (commit \texttt{348577b}, December 6, 2026); OSV-Scanner v2.8.0 ships the change (see the ethics and disclosure statement).

The record of Fig.~\ref{fig:2} shows the effect (Table~\ref{tab:9}).
\begin{table}[tbp]
\caption{OSV-Scanner 2.5.1 offline on the record of Fig.~\ref{fig:2} and on its R2 rewrite}
\label{tab:9}
\footnotesize
\begin{tabularx}{\textwidth}{@{}lLLL@{}}
\toprule
\textbf{Query} & \textbf{[\texttt{GIT}, \texttt{ECOSYSTEM}] (published layout)} & \textbf{[\texttt{ECOSYSTEM}, \texttt{GIT}] (after R2)} & \textbf{Specification}\\
\midrule
1.0 & Affected & Affected & Affected\\
1.5 & \textbf{Not affected} & Affected & Affected\\
2.0 & Not affected & Not affected & Not affected\\
\bottomrule
\end{tabularx}
\end{table}

A static model of the scanner's control flow was written from its source after an earlier replay (Appendix~\ref{sec:VI-E}) and a run on a second snapshot (Section~\ref{sec:VI-C}) had exposed the behaviour. It was fixed in a kit archived on November 18, 2026 (archive SHA-256 \texttt{abaeb03184f1...}), before the frozen run of November 19. Its agreement with the scanner on every query confirms the mechanism; it is not a blind prediction of which pairs change, and no independent prediction was recorded. Conformance is a separate question, answered by the specification evaluator, which differs from the model in one line: it skips a non-ecosystem range instead of stopping at it.

\subsection{Corpus-Scale Test}\label{sec:VI-B}

E2 queried all 41,117 PyPI releases that existed at the cutoff for the 325 packages with a record in the [\texttt{GIT}, \texttt{ECOSYSTEM}] layout (1,517 records). The R2 arm rewrote 1,569 records, withdrawn ones included, and changed nothing else (Table~\ref{tab:10}).
\begin{table}[tbp]
\caption{E2 checks and results}
\label{tab:10}
\footnotesize
\begin{tabularx}{\textwidth}{@{}LL@{}}
\toprule
\textbf{Check} & \textbf{Result}\\
\midrule
Placebo copy vs.\ original & 0 differing answers in 41,117 queries\\
Static model vs.\ observed, original arm & 0 mismatches in 41,117 queries\\
Static model vs.\ observed, R2 arm & 0 mismatches in 41,117 queries\\
Release--advisory pairs whose membership changes & 98\\
\quad\ldots{} in which the advisory appears only after R2 & 98\\
Distinct releases among those pairs & 87\\
\quad\ldots{} that are yanked & 0\\
Advisories / packages & 16 / 13\\
Pairs in ranges bounded by a fix / open ranges & 20 pairs, 17 releases, 6 advisories / 78 pairs, 10 advisories\\
\bottomrule
\end{tabularx}
\end{table}

Three units appear in this section and should not be mixed. The 41,117 releases are the scan: every release of every package that could reach the defect. The 98 pairs, 87 releases and 16 advisories are what changed; pairs exceed releases because keystone's 8 releases change under two advisories each, mlflow 2.11.5 under three and mlflow 2.13.3 under two. The releases whose advisory set changed are 0.21\% of those scanned (87 of 41,117); 98 of 41,117 is not a release share, because one release can gain several advisories. Five advisories account for 64 of the 98 pairs. The 20 bounded pairs are the subset examined in source (Section~\ref{sec:VI-D}). Every change runs in one direction: the published layout hides the advisory and the rewritten layout reports it, and the specification sides with the rewritten layout. Appendix~\ref{app:A} lists the 16 advisories.

\subsection{Why These Releases, and a Second Snapshot}\label{sec:VI-C}

\begin{figure}[tbp]
\centering
\includegraphics[width=\textwidth]{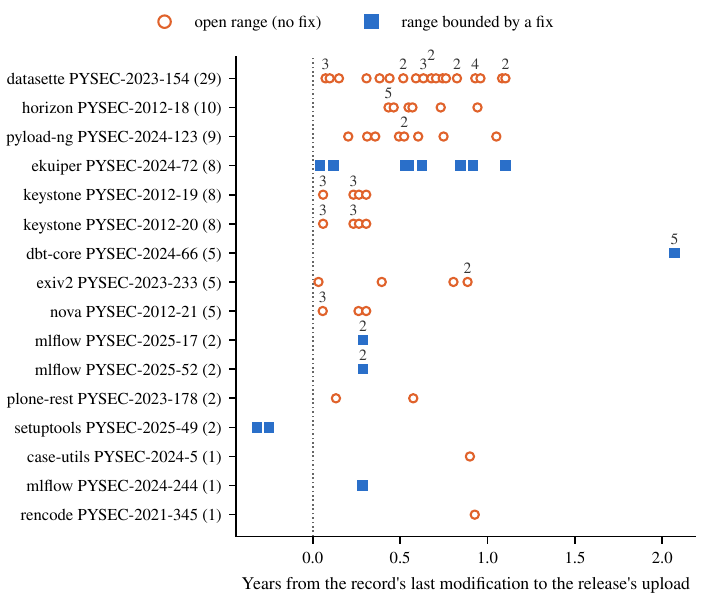}
\caption{Upload time of each release that gains an advisory under R2, relative to that advisory's last modification; one point per release--advisory pair and one row per advisory (pairs in parentheses). In 96 of the 98 pairs the release was uploaded after the record was last modified, so a list generated at that modification could not have included it; the two exceptions are setuptools 75.3.3 and 75.3.4, left of zero. Within each advisory, uploads were sorted by time and a new group started whenever the gap between consecutive uploads exceeded six days; each marker is drawn at its group's mean time, and a number above a marker gives the group's size when it exceeds one. dbt-core's five releases were uploaded within about five hours. AI-assisted plot (Claude Opus 5.5; Section~\ref*{sec:IV-F})}
\label{fig:5}
\end{figure}

With the ecosystem range unread, the scanner's answer depends on whether someone enumerated the release into \texttt{versions}. In all 98 changed release--advisory pairs, the release is absent from the advisory's explicit \texttt{versions} list. Eighty-five of the 87 releases (96 of the 98 pairs) were uploaded after the advisory was last modified; if the list was last generated no later than that modification and only from releases that existed then, no enumeration of the record could have included them. The other two, setuptools 75.3.3 (January 14, 2026) and 75.3.4 (February 8, 2026), predate the record's last modification on May 11, 2026 and are still absent from its list. Fig.~\ref{fig:5} shows the timing of every pair.

If list freshness drives the result, then changing only the lists should change the count, with the scanner and the eligible releases held fixed. An earlier run provides that comparison. On November 18, 2026, the same E2 procedure was run on records rebuilt from the PyPA advisory-database source files at commit \texttt{58e404c} \citep{pypa2026advisorydb} and converted to OSV, with the same OSV-Scanner binary (\texttt{f9f25499...}), the same cutoff and the same sampling rule, which again gave 41,117 probes. Its 1,517 records have the same identifiers, package names, range types and \texttt{ECOSYSTEM} events as in the frozen snapshot; their \texttt{versions} lists differ for 255 of them. That run changed 184 release--advisory pairs across 30 records and 21 packages. All 98 pairs of the frozen run are among the 184, and every release in the 184 is in the frozen probe set. Each of the other 86 pairs (22 records, 16 packages) involves a release that the frozen snapshot's \texttt{versions} list enumerates and the source file's list does not. This corroborates the reading that the difference between the two runs comes from which releases the lists enumerate, not from which releases were eligible, and that the defect is the same in both. It does not prove that the two probe sets were identical: equal probe counts and shared changed releases are consistent with that, but the earlier probe list was not kept. Two limits apply. The comparison was run before the frozen study, as review evidence, with the same tooling as E2, so it is not an independent check. Its outputs and the record-by-record comparison are in the artifact (results/supplementary), but the converted input archive (SHA-256 \texttt{bf5ddc65...}) and the run's probe list were not preserved, so its outputs can be recounted but the run cannot be repeated from the artifact.

\subsection{Which Answer Is Right}\label{sec:VI-D}

On membership the specification is unambiguous, and the scanner's original answer does not conform to it. Whether the releases are vulnerable is a different question that membership cannot settle and the invariance tests do not need. It bears on the practical claim, so an exploratory source check (S1) examined the 20 pairs whose ranges are bounded by a fix (6 advisories, 17 releases).

The mapping ran in four steps. First, the change that fixed each advisory was identified from the record's \texttt{GIT fixed} commit or, where that commit was not the fix, from the pull request or commit the advisory cites. Second, the code that change introduced was located in the release the advisory names as fixed, giving a marker string and the function it changes. Third, every file PyPI holds for each changed release, one wheel and one source distribution in every case, was searched for the marker and the function. Fourth, the file holding the function was compared with the preceding release of the same branch, and the maintenance release's changed lines were searched for the vulnerable feature's identifiers. Nothing was installed or run. Table~\ref{tab:11} summarizes the results, and Appendix~\ref{app:C} gives archive names, hashes, markers and controls.
\begin{table}[tbp]
\caption{Source check of the bounded E2 pairs (S1). The first five rows report marker searches; the last reports implementation scope}
\label{tab:11}
\scriptsize
\setlength{\tabcolsep}{3pt}
\begin{tabularx}{\textwidth}{@{}P{2.1cm}P{1.9cm}P{1.1cm}LL@{}}
\toprule
\textbf{Advisory} & \textbf{Changed releases} & \textbf{Identified fix in shipped code} & \textbf{Controls: earlier / named fixed release} & \textbf{Finding}\\
\midrule
PYSEC-2024-66 (dbt-core) & 1.1.6, 1.2.7, 1.3.8, 1.4.10, 1.5.12 & Absent & Earlier release of each branch: absent / 1.6.14: present (an opt-in flag, off by default) & Function present; its file identical to the pre-fix predecessor\\
\addlinespace
PYSEC-2025-17 (mlflow) & 2.11.5, 2.13.3 & Absent & 2.11.4, 2.13.2: absent / 2.19.0: present & As above\\
\addlinespace
PYSEC-2025-52 (mlflow) & 2.11.5, 2.13.3 & Absent & 2.11.4, 2.13.2: absent / 3.1.0: present & As above\\
\addlinespace
PYSEC-2024-244 (mlflow) & 2.11.5 & Present & 2.11.0: absent / 2.12.1: present & Fixed functions identical to 2.12.1 (a backport)\\
\addlinespace
PYSEC-2025-49 (setuptools) & 75.3.3, 75.3.4 & Present & 75.3.2: absent / 78.1.1: present & 75.3.3: fixed functions identical to 78.1.1. 75.3.4: the same \texttt{\_sanitize}; its download-name function adds a further check\\
\addlinespace
PYSEC-2024-72 (ekuiper) & 8 builds & --- & --- & Implementation scope, not a marker search: the distribution is a Python plugin library with no Go code\\
\bottomrule
\end{tabularx}
\end{table}

In the exploratory source check, 9 of the 20 bounded release--advisory pairs lacked the identified fix while retaining the function it changes. These 9 pairs span 7 distinct package releases: dbt-core's five maintenance releases of August 2026 and two mlflow maintenance releases of September 2026. In each, the file holding that function is byte-identical to the preceding release of the branch, which predates the fix, and no changed line mentions the vulnerable feature. In 3 pairs the release ships the identified change: mlflow 2.11.5 and setuptools 75.3.3 hold functions byte-identical to those of the named fixed release, and setuptools 75.3.4 holds the same \texttt{\_sanitize} together with a \nolinkurl{_resolve_download_filename} that adds a further check. In 8 the advisory names a PyPI distribution that does not ship the vulnerable code. In those 11 pairs the stale \texttt{versions} list, which omits the advisory, agrees with what the shipped code shows about the identified change; that agreement says nothing about exploitability. mlflow 2.11.5 falls on both sides, lacking the identified change for two advisories and shipping it for a third, so each finding applies to a release--advisory pair, not to a whole release.

Three mappings required interpretation, and a second reader could reasonably record any of them as uncertain. PYSEC-2025-52's \texttt{GIT fixed} commit is a version-bump commit, so the fix was taken from the pull request the advisory cites. The commit cited by PYSEC-2025-49 adds a check that the named fixed release 78.1.1 does not ship, so the fix was taken from the code 78.1.1 actually ships. PYSEC-2025-17's cited commit, titled ``set minlength'', changes only the browser-side signup form, while the advisory says that ``an admin is able to create a new user account without setting a password''. A follow-up read (S1b) of the server-side \texttt{create\_user} handler found that the named fixed release 2.19.0 adds a check rejecting an empty password, that 2.11.5 and 2.13.3 lack it, and that their handlers are byte-identical to those of 2.11.4 and 2.13.2. That establishes only that the two releases lack the check the fixed release adds. It does not establish that they are exploitable, and a constraint enforced outside the package would not appear in it.

S1 establishes less than vulnerability status. An absent fix with the function it changes present is evidence that a release is affected; it does not exclude a correction elsewhere, a disabled code path or a configuration that avoids the defect. For dbt-core the identified fix is an opt-in project flag that defaults to off: with the default, even the named fixed release keeps the earlier behaviour and only issues a deprecation warning, so what 1.5.12 lacks is the option to refuse package overrides (Appendix~\ref{app:C}). S1 is also not the adjudication that the project's frozen protocol (v6, Appendix~\ref{app:C}) specifies: a hash-ranked sample with matched controls, judged by blinded human reviewers with artifact-level labels and explicit unknowns. That protocol has not been run. S1 instead examined every bounded pair, unblinded, by marker search with historical-release controls, and an AI assistant performed it. The author has since checked one of its mappings, dbt-core 1.5.12 (Appendix~\ref{app:E}); no person has checked the others. The 78 pairs in open ranges are unchecked.

\section{pip-audit: Upgrade Decisions Under Regrouping (E3, E4)}\label{sec:VII}

\subsection{Mechanism and Its Reach at L3}\label{sec:VII-A}

In the pinned source, pip-audit's OSV service loops over an advisory's entries for the package. For each entry it assigns a new list of fixed versions, taken from the entry's first \texttt{ECOSYSTEM} range, and then leaves the range loop (\nolinkurl{pip_audit/_service/osv.py}, lines 130--150 at commit \texttt{8894eb8} \citep{pipaudit2026}). The list is sorted afterwards. A later entry therefore overwrites an earlier one, and a second \texttt{ECOSYSTEM} range in the same entry is never read (Fig.~\ref{fig:4}(b)). FaultMaven's pull request \#2367 had identified the same reassignment earlier (Section~\ref{sec:I}). A pip-audit maintainer has since described the behaviour as ``a small oversight when we collect fix candidates'' and labelled the report a bug \citep{pipaudit2026issue1146}; a pull request with a fix is open \citep{pipaudit2026pr1147}.

E5 part A applied each relation to every non-withdrawn, non-malware PyPI record and compared the set of fixed versions pip-audit's own parser returns, ignoring order (Table~\ref{tab:12}). The parser reads 15,373 record/package pairs; the 10 that fail to parse (Section~\ref{sec:V}) are left out. The ``rewritten'' column counts pairs whose record the rewrite changes, not pairs the rewrite can affect. R1 can change the extracted set only where a record has at least two entries for the package: of the 2,579 rewritten pairs, 637 have one such entry, and among the other 1,942 the set changes for 1,912 (98.5\%). R2's zero is structural: in each of the 1,516 rewritten pairs every matching entry has at most one \texttt{ECOSYSTEM} range, so moving it gives the parser nothing new to read, and the null does not show that arbitrary range permutations are harmless. R3's 15,140 rewritten pairs include 23 with a non-PEP 440 event and 3 with two events at one version, which lie outside the relation's domain; none of the 15,140 changes, so the result is 0 of 15,114 within the domain. One pair rewritten by both R4 splits, scrapy under PYSEC-2024-258, has an interval ending at 2.0.0 where the next begins, which fails R4's ``not touching'' precondition. Restricted to the 1,814 pairs that satisfy it, the extracted set changes for 1,810 (range split) and 1,811 (entry split).
\begin{table}[tbp]
\caption{Pairs whose extracted fix set changes under each relation (E5 part A). Executed counts first; in parentheses, the pairs that satisfy the relation's precondition (Section~\ref{sec:VII-A})}
\label{tab:12}
\footnotesize
\begin{tabularx}{\textwidth}{@{}Lrr@{}}
\toprule
\textbf{Relation} & \textbf{Pairs whose record the rewrite changes} & \textbf{Pairs whose extracted fix set changes}\\
\midrule
R1, reverse entry order & 2,579 & \textbf{1,912}\\
R4, split a multi-interval range into ranges & 1,815 (1,814 eligible) & \textbf{1,811} (1,810 eligible)\\
R4, split a multi-interval range into entries & 1,815 (1,814 eligible) & \textbf{1,812} (1,811 eligible)\\
R2, move \texttt{ECOSYSTEM} ranges first & 1,516 & 0\\
R3, reverse event order & 15,140 (15,114 in domain) & 0\\
R7, duplicate each entry & 15,373 & 0\\
\bottomrule
\end{tabularx}
\end{table}

The split-entry layout accounts for the loss already present in published data. All 1,907 lossy pairs of Section~\ref{sec:V} have several entries for the package. In 1,903 the declared fixed versions are spread over those entries. In the other 4 (two openexr advisories, one for Plone and one for mysql-connector-python) only one matching entry declares a fixed version, and a later matching entry has an \texttt{ECOSYSTEM} range ending in \texttt{last\_affected}, so the extracted set is empty. In the Plone record, GHSA-jcwh-rj6j-vm75, an entry with a \texttt{versions} list and no range follows that one. (It is a different advisory from the Plone record of Table~\ref{tab:13}.)

\subsection{Controlled Decisions (E3)}\label{sec:VII-B}

E3 ran pip-audit's command-line interface in dry-run fix mode on four records and 11 installed releases, each listed by PyPI at the cutoff. The records were inherited from an earlier tool kit, which had hard-coded them with one PyPI-listed release from each affected interval; how the four were chosen was not recorded. Every record first ran in the four control arms of Section~\ref{sec:IV-D}, which gave identical decisions for all 11 releases, so re-serialization and removing \texttt{database\_specific} change nothing on their own. In all, E3 made 63 runs: 44 in the control arms (four for each of 11 releases), the 15 comparisons of Table~\ref{tab:13}, and four merges of the normalized Wagtail record.

The rewritten arms follow the precondition of R4. Wagtail's four entries (GHSA-3vrh-m9w7-v94f) are identical apart from \texttt{ranges} and \texttt{versions}, so merging them is a direct instance of the relation; the merged entry has one range with the four intervals and a \texttt{versions} list that is the union of the four lists. Plone's first entry (GHSA-f5h9-3hpf-9j8m) carries an extra \texttt{database\_specific} key, \nolinkurl{last_known_affected_version_range} with value \texttt{<= 4.1}, so the published record fails the precondition, and the merge is applied to the normalized copy instead. For the two PyPA records (Django PYSEC-2011-2, whose single range covers [0, 1.2.7) and [1.3, 1.3.1), and JupyterLab PYSEC-2026-4057, covering [4.5.0, 4.5.11) and [4.6.0, 4.6.4)), the rewrites split the published multi-interval range into separate ranges or separate entries. Table~\ref{tab:13} gives every comparison.
\begin{table}[tbp]
\caption{The 15 E3 comparisons. ``Baseline'' is the control arm that satisfies the precondition: published for Wagtail, Django and JupyterLab, normalized for Plone; all four control arms agree}
\label{tab:13}
\footnotesize
\begin{tabularx}{\textwidth}{@{}lllLl@{}}
\toprule
\textbf{Installed release} & \textbf{Baseline decision} & \textbf{Rewrite} & \textbf{Rewritten decision} & \textbf{Changed}\\
\midrule
Wagtail 7.0.8 & 8.0rc2 & Entries merged & 7.0.9 & Yes\\
Wagtail 7.2 & 8.0rc2 & Entries merged & 7.3.4 & Yes\\
Wagtail 7.4 & 8.0rc2 & Entries merged & 7.4.3 & Yes\\
Wagtail 8.0rc1 & 8.0rc2 & Entries merged & 8.0rc2 & No\\
Plone 4.1 & 4.3.2 & Entries merged (normalized) & 4.1.1 & Yes\\
Plone 4.2 & 4.3.2 & Entries merged (normalized) & 4.2.6 & Yes\\
Plone 4.3.1 & 4.3.2 & Entries merged (normalized) & 4.3.2 & No\\
Django 1.2.6 & 1.2.7 & Split into entries & 1.3.1 & Yes\\
Django 1.2.6 & 1.2.7 & Split into ranges & 1.2.7 & No\\
Django 1.3 & 1.3.1 & Split into entries & 1.3.1 & No\\
Django 1.3 & 1.3.1 & Split into ranges & Skip: no fix found & Yes\\
JupyterLab 4.5.10 & 4.5.11 & Split into entries & 4.6.4 & Yes\\
JupyterLab 4.5.10 & 4.5.11 & Split into ranges & 4.5.11 & No\\
JupyterLab 4.6.3 & 4.6.4 & Split into entries & 4.6.4 & No\\
JupyterLab 4.6.3 & 4.6.4 & Split into ranges & Skip: no fix found & Yes\\
\bottomrule
\end{tabularx}
\end{table}

Nine of the 15 comparisons changed the decision, seven to a different release and two to a skip. pip-audit's JSON report shows the L3 cause directly: for Wagtail it lists one fixed version (8.0rc2) as published and four after merging, and for Plone one (4.3.2) before merging and three (4.1.1, 4.2.6, 4.3.2) after. Merging the normalized Wagtail record gives the same decisions as merging the published one.

The direction depends on which layout is the published one. Merging GitHub's per-branch entries moved every changed Wagtail and Plone proposal back onto the installed branch. Splitting PyPA's single range pushed the Django and JupyterLab proposals onto a newer branch, or left the package unfixed because the one range pip-audit still reads ends below the installed version. Every proposed release is listed by PyPI at the cutoff and none is yanked. The comparisons share four hand-picked records and are not independent, so 9 of 15 is an existence result, not a rate.

\subsection{A Frame Chosen by Input (E4)}\label{sec:VII-D}

\textbf{Frame.} The frame starts from the 1,907 lossy pairs of Section~\ref{sec:V} (1,110 advisories, 183 packages), chosen by what the parser does to the input and not by any outcome. Table~\ref{tab:flow} follows them to the replay. Thirty pairs in six packages were excluded because another record of the same package has an event that is not a PEP 440 version or two events at one version, which the study's evaluator does not support. A witness must be a release that PyPI lists at the cutoff, that lies in the interval and that the evaluator places in the record. Thirty-three further pairs (18 packages) have no such release in any of their 80 intervals, mostly branches whose releases PyPI does not list, such as Django 0.91 to 1.1. In the remaining 1,844 pairs, 73 of 5,720 intervals have no such release, which leaves 5,647 witnesses in 174 packages. Where an interval has eligible releases, the witness is the newest non-yanked final release, failing that the newest final release, failing that the newest non-yanked release, and failing that the newest release. Nineteen witness intervals, all outside TensorFlow, end in a \texttt{last\_affected} event and so declare no fixed version of their own. TensorFlow's three distributions contribute 3,782 witnesses from 1,143 pairs and 383 advisories (380 name all three distributions, 3 name one); the other 701 pairs give 1,865 witnesses. As a control, 400 pairs were drawn with Python's \texttt{random.Random(20261118).sample} from the 11,778 non-malware fix-bearing pairs the parser reads completely, sorted by advisory identifier and package name. Nine of them fall in packages with an unsupported record and 20 have no eligible release, and the remaining 371 yield 511 witnesses in 202 packages, replayed identically. Table~\ref{tab:15} gives the results, pooled first and then by stratum.
\begin{table}[tbp]
\caption{From the lossy pairs to the replayed witnesses (E4). Packages and intervals remaining after each step; removals are negative. Check: $5{,}875 - 75 - 80 - 73 = 5{,}647$}
\label{tab:flow}
\footnotesize
\begin{tabularx}{\textwidth}{@{}Lrrrr@{}}
\toprule
\textbf{Step} & \textbf{Pairs} & \textbf{Packages} & \textbf{Intervals} & \textbf{Witnesses}\\
\midrule
Lossy pairs in the snapshot (Section~\ref{sec:V}) & 1,907 & 183 & 5,875 & \\
\quad Another record of the package is unsupported & $-$30 & 177 & $-$75 & \\
\quad No interval has an eligible release & $-$33 & 174 & $-$80 & \\
Replayed lossy pairs & 1,844 & 174 & 5,720 & \\
\quad Intervals with no eligible release & & & $-$73 & \\
\quad Witnesses, all lossy pairs & 1,844 & 174 & 5,647 & 5,647\\
\qquad TensorFlow's three distributions & 1,143 & 3 & 3,782 & 3,782\\
\qquad Outside TensorFlow & 701 & 171 & 1,865 & 1,865\\
\midrule
Control pairs drawn (seed 20261118) & 400 & 213 & 544 & \\
\quad Another record of the package is unsupported & $-$9 & 211 & $-$11 & \\
\quad No interval has an eligible release & $-$20 & 202 & $-$21 & \\
Replayed control pairs & 371 & 202 & 512 & \\
\quad Intervals with no eligible release & & & $-$1 & \\
\quad Witnesses, control & 371 & 202 & 511 & 511\\
\bottomrule
\end{tabularx}
\end{table}
\begin{table}[tbp]
\caption{E4 decisions changed, pooled and by stratum. Parenthesized ranges are package-cluster intervals (Section~\ref{sec:IV-D}); percentages are rounded half up to one decimal}
\label{tab:15}
\scriptsize
\setlength{\tabcolsep}{3pt}
\begin{tabularx}{\textwidth}{@{}Lrrlll@{}}
\toprule
\textbf{Stratum} & \makecell[r]{\textbf{Witnesses}\\\textbf{(distinct}\\\textbf{installed}\\\textbf{releases)}} & \textbf{Pkgs.} & \makecell[l]{\textbf{All records}\\\textbf{restored:}\\\textbf{changed}} & \makecell[l]{\textbf{Selected record}\\\textbf{restored:}\\\textbf{changed}} & \makecell[l]{\textbf{All restored,}\\\textbf{per distinct}\\\textbf{release}}\\
\midrule
Lossy pairs, all & 5,647 (1,219) & 174 & \textbf{1,741 (30.8\%; 22.3--65.9\%)} & 209 (3.7\%; 1.5--15.9\%) & 613 (50.3\%)\\
Lossy pairs, excluding TensorFlow & 1,865 (1,122) & 171 & \textbf{982 (52.7\%; 32.1--69.6\%)} & 205 (11.0\%; 7.5--17.8\%) & 597 (53.2\%)\\
Lossy pairs, TensorFlow & 3,782 (97) & 3 & 759 (20.1\%; one cluster) & 4 (0.1\%) & 16 (16.5\%)\\
Control: pairs parsed completely & 511 (387) & 202 & 69 (13.5\%; 6.8--20.4\%) & 0 & 53 (13.7\%)\\
\quad\ldots{} no lossy record on the query path & 271 & --- & 0 & 0 & ---\\
\quad\ldots{} a lossy record answers some query & 240 & --- & 69 (28.8\%) & 0 & ---\\
\bottomrule
\end{tabularx}
\end{table}

\begin{figure}[tbp]
\centering
\includegraphics[width=\textwidth]{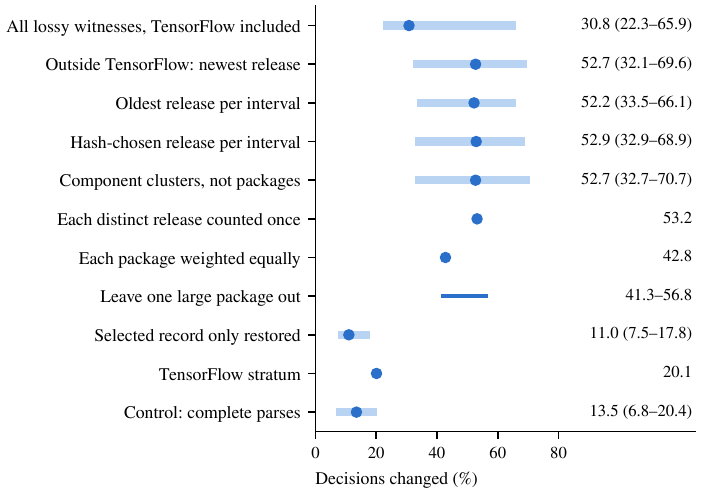}
\caption{Share of E4 decisions that change when the dropped fixed versions are restored: all lossy witnesses, then the witnesses outside TensorFlow under each witness rule and weighting, with the selected-record arm, the TensorFlow stratum and the control frame for comparison. Bars are package-cluster intervals (component clusters in the fifth row); the leave-one-out row is the range of rates as each of the ten largest packages is removed. AI-assisted plot (Claude Opus 5.5; Section~\ref*{sec:IV-F})}
\label{fig:6}
\end{figure}

\textbf{Units.} For the baseline and all-record arms, a witness's decision depends only on the installed release, so witnesses that share a release share those decisions; the last column counts each release once. Under the selected-record arm the decision also depends on which advisory is restored, and 201 of the 1,122 distinct releases outside TensorFlow (17.9\%) change for at least one of their witnesses. Within the frozen frame, 982 of 1,865 is exact. The interval is a package-composition sensitivity analysis, not a sampling interval, since the packages are not treated as a sample from a population: it resamples packages as clusters (2,000 replicates), with TensorFlow's three distributions as one cluster. Resampling connected components instead, where packages named together in any record form one cluster (141 components outside TensorFlow; the largest joins 11 Plone packages), gives 32.7--70.7\%. Weighting each package equally gives 42.8\%, and 120 of the 171 packages have at least one changed witness. Leaving out one of the ten largest packages at a time moves the rate between 41.3\% (without Django's 395 witnesses) and 56.8\% (without Plone's 135). The witness, release and package answers differ because a few packages with many affected intervals, Django above all, change more often than the typical package. No single percentage is the effect size. Fig.~\ref{fig:6} places these variants side by side with the witness-choice runs described next.

\textbf{The two arms, witness by witness.} Table~\ref{tab:paired} pairs the selected-record and all-record arms. In every stratum, each decision that the selected-record arm changes also changes when every record is restored, so the 205 are nested in the 982, and 777 decisions outside TensorFlow change only under the broader intervention. Outside TensorFlow, where both arms change a decision, they reach the same target in 182 of 205 cases (186 of 209 pooled). In the control frame, where the selected record is complete by construction, only the all-record arm changes anything. That the selected-only cell is empty is an empirical result here, not a consequence of the argument in Section~\ref{sec:III-C}.

Compared with each other rather than with the baseline, the two strategies give different final decisions for 1,555 of 5,647 witnesses (27.5\%) and, outside TensorFlow, for 800 of 1,865 (42.9\%): the 777 that only the broader correction changes and the 23 where both corrections change the decision but reach different targets (23 of the 205 that both change, 11.2\%). The 1,741 and the 1,555 answer different questions: the first counts decisions that the full restoration moves away from the published one, the second counts decisions on which the two restorations disagree with each other.

Repeated releases do not account for the disagreement. Counted once per distinct installed release outside TensorFlow, restoring every record changes the decision for 597 releases, and Table~\ref{tab:releasesplit} splits them by what the selected-record corrections in the frame did. For 418 of them (70.0\%) no tested selected-record correction reproduces the all-record decision. The word \emph{tested} limits the claim: 413 of the 597 releases have a single selected record in the frame and 184 have several, so the replay cannot show that every possible single-advisory correction would fail, nor that each of the 777 witnesses needs several records corrected at once, since one other advisory may account for some of them. The 22 releases in the middle row of the table are distinct releases; the 23 different-target cases of Table~\ref{tab:paired} are witnesses.

\begin{table}[tbp]
\caption{E4 decisions under the two restoration arms, witness by witness. The row below the last rule counts witnesses on which the two arms reach different final decisions; it is derived from the rows above it (all records only, plus both arms with different targets)}
\label{tab:paired}
\footnotesize
\begin{tabularx}{\textwidth}{@{}Lrrrr@{}}
\toprule
\textbf{Decision changed by} & \makecell[r]{\textbf{Outside}\\\textbf{TensorFlow}} & \textbf{TensorFlow} & \makecell[r]{\textbf{All lossy}\\\textbf{pairs}} & \textbf{Control}\\
\midrule
Neither arm & 883 & 3,023 & 3,906 & 442\\
Selected record only & 0 & 0 & 0 & 0\\
All records only & 777 & 755 & 1,532 & 69\\
Both arms, same target & 182 & 4 & 186 & 0\\
Both arms, different targets & 23 & 0 & 23 & 0\\
\midrule
Total & 1,865 & 3,782 & 5,647 & 511\\
\midrule
Direct comparison of final decisions & 800 & 755 & 1,555 & 69\\
\bottomrule
\end{tabularx}
\end{table}
\begin{table}[tbp]
\caption{The 597 distinct installed releases outside TensorFlow whose decision changes when every record is restored, by the outcome of the selected-record corrections in the frame. Each row excludes the rows above it}
\label{tab:releasesplit}
\footnotesize
\begin{tabularx}{\textwidth}{@{}Lrr@{}}
\toprule
\textbf{Selected-record corrections tested for the release} & \textbf{Releases} & \textbf{Share}\\
\midrule
None changes the published decision & 396 & 66.3\%\\
At least one changes it, none matches the all-record decision & 22 & 3.7\%\\
At least one matches the all-record decision & 179 & 30.0\%\\
\midrule
Total & 597 & 100.0\%\\
\bottomrule
\end{tabularx}
\end{table}

\begin{figure}[tbp]
\centering
\includegraphics[width=\textwidth]{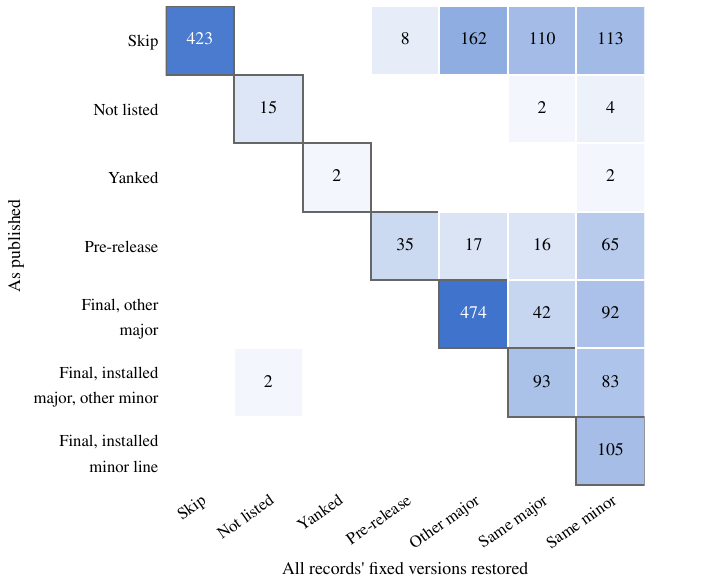}
\caption{Outcome class of pip-audit's decision as published (rows) against the class after every record's fixed versions are restored (columns), for the 1,865 witnesses outside TensorFlow. Counts are witnesses; shading grows with the square root of the count. Each target takes the first class that applies, in the order skip, not listed at the cutoff, yanked, pre-release or development release, then final release on the installed minor line, on the installed major, or on another major. Column labels are shortened: other major, same major and same minor stand for a listed final release on another major version, on the installed major but another minor line, and on the installed minor line. An outlined diagonal cell keeps its class, but the proposed release can still change within it; Table~\ref{tab:16} groups the same cells. AI-assisted plot (Claude Opus 5.5; Section~\ref*{sec:IV-F})}
\label{fig:7}
\end{figure}

\textbf{What changes.} Across all lossy witnesses, 3,906 decisions stay the same, 589 move to a lower release and 1,152 skips become proposals. No decision moves higher and no proposal becomes a skip. Outside TensorFlow the split is 883, 589 and 393. Table~\ref{tab:16} pairs each witness's outcome class as published with its class after every record's fixes are restored, and Fig.~\ref{fig:7} shows the same pairs as a full matrix of the seven classes. A listed final release is a final, non-yanked release that PyPI lists at the cutoff. Of the 982 changed decisions outside TensorFlow, 718 move to another outcome class and 264 change the proposed release within the same class; the other 883 do not change.
\begin{table}[tbp]
\caption{Paired outcome classes outside TensorFlow}
\label{tab:16}
\footnotesize
\begin{tabularx}{\textwidth}{@{}Lrr@{}}
\toprule
\textbf{As published $\rightarrow$ all records restored} & \textbf{Witnesses} & \makecell[r]{\textbf{Distinct installed}\\\textbf{releases}}\\
\midrule
Skip $\rightarrow$ skip & 423 & 218\\
Skip $\rightarrow$ listed final release on the installed minor line & 113 & 62\\
Skip $\rightarrow$ listed final release on the installed major, other minor & 110 & 63\\
Skip $\rightarrow$ listed final release on another major & 162 & 91\\
Skip $\rightarrow$ pre-release & 8 & 7\\
Listed final on another major $\rightarrow$ the same class & 474 & 281\\
Listed final on another major $\rightarrow$ listed final on the installed major or minor line & 134 & 83\\
Pre-release $\rightarrow$ listed final release & 98 & 60\\
Pre-release $\rightarrow$ pre-release & 35 & 28\\
Listed final on the installed major $\rightarrow$ installed minor line & 83 & 57\\
Listed final on the installed minor line or major $\rightarrow$ the same class & 198 & 151\\
Not listed or yanked $\rightarrow$ listed final release & 8 & 7\\
Other: not listed or yanked in both arms, or listed final to not listed & 19 & 14\\
\midrule
Total & 1,865 & 1,122\\
\bottomrule
\end{tabularx}
\end{table}

The clearest operational result is the first block. Of the 816 witnesses outside TensorFlow that pip-audit skipped as published, 385 (47.2\%) receive a proposal for a listed, non-yanked final release once every record's fixed versions are restored, 223 on the installed major version and 162 on another; 423 stay skipped and 8 get a pre-release. Counted once per installed release, 216 of the 441 skipped releases (49.0\%) receive such a proposal, in 48 packages, 125 of them on the installed major; every witness of a release falls in the same pair of classes, so the deduplication loses nothing. The change is not all gain: two decisions move the other way, from a listed final release to a target that PyPI does not list (autogluon-multimodal 0.4.3 and django-mfa2 2.5.1). A listed release is a proposal, not a remediation: being listed establishes neither that it installs in a given environment nor that it is free of vulnerabilities beyond what the frozen records say.

The pairs say more than the margins. Over the 1,865 witnesses, proposals that leave the installed major version go from 701 (37.6\%) to 666 (35.7\%), a net change of 35, while proposals of every kind rise by 393, from 1,049 to 1,442. Listed final releases on another major even rise, from 608 to 653, because 162 former skips become such proposals. A lower target is an ordering, not a verdict: whether it is easier to adopt depends on compatibility with the user's environment, which was not tested.

\textbf{Where the change comes from.} Over all 5,647 lossy witnesses, TensorFlow included, 3,807 intervals declare a fixed version that the parser drops; there, restoring the selected record changes 207 decisions (5.4\%) and restoring every record 967 (25.4\%). In the 1,821 intervals whose fixed version the parser keeps, restoring the selected record changes 2 decisions, both through a candidate re-query that lands in one of the record's lost intervals, while restoring every record changes 770 (42.3\%). The higher rate is not an effect of keeping the fix, since the two groups hold different packages and intervals; it shows that a complete endpoint for the interval under study does not settle the package's outcome. The other 19 intervals end in \texttt{last\_affected} and declare no fixed version of their own; there the selected-record arm changes nothing and the all-record arm changes 4. The control frame separates the two mechanisms. A record counts as on the query path if it answers any query on the published or the all-record trace. Where no record on the path is lossy (271 control witnesses), no arm changes any decision. Where the selected record is complete but a lossy record answers one of the queries (240), restoring the selected record changes nothing and restoring every record changes 69. In all 240 the lossy record already answers a query on the published trace: at the installed version for 239, and at a later candidate for one. The hydra-core case of Section~\ref{sec:I} is one of these 69. The 240 and the 271 are not randomized comparison groups; the evidence for the mechanism is each witness's paired change.

\textbf{Robustness and validation.} Taking the oldest or a hash-ranked eligible release in each interval instead of the newest gives 973 (52.2\%) and 987 (52.9\%) changed decisions outside TensorFlow, against 982 (52.7\%). All 1,976 distinct membership queries the arms reached were re-run through OSV-Scanner. The specification evaluator differed from the scanner on two of them, both range-order cases from Section~\ref{sec:VI}, and with the scanner's answers in their place the headline stays at 982 of 1,865. The placebo arm reproduced the baseline decision for all 6,158 witnesses. Appendix~\ref{app:F} gives these checks in full, together with the earlier runs that preceded E4.

These rates describe a designed frame, one witness per affected interval. They are not the share of installations whose upgrade would change. The frame covers the 1,844 lossy pairs that remain after the exclusions of Table~\ref{tab:flow}, but a parser fix reaches further: in the control, decisions changed for 69 of the 240 witnesses whose query path included a lossy record, although the record selected for each was complete.

\section{One Relation Set, Three Consumers (E5, E6)}\label{sec:VIII}

Applied to each consumer at the layer it owns, the relations separate the three tools. OSV-Scanner fails only through its range-order exit, which PyPA's layout triggers. pip-audit fails on entry order and on regrouping, which GitHub's split-entry layout triggers. uv keeps every parseable fixed version under every rewrite tested but shows the user whatever order and repetition the record happens to have.

\subsection{OSV-Scanner Under the Other Relations}\label{sec:VIII-A}

E5 part B applied E2's arm design to the remaining relations. Seventy-five packages were drawn at random (seed 20261118) from the 151 whose records R4 rewrites, and 75 from the 247 whose records R1 rewrites but R4 does not; 149 of them have at least one release at the cutoff. Up to 30 releases of each were sampled, seeded per package, giving 4,097 queries, of which 2,657 return at least one advisory in the original arm. Each query ran once against an offline database per arm. Within the sampled packages the arms rewrite 842 records (R1), 3,204 (R3), 975 (each R4 variant) and 3,231 (R7). No relation changed any answer.

The null result has a reach that a small test shows. R4 into entries moves each interval after the first into a new entry with only an \texttt{ECOSYSTEM} range, so OSV-Scanner reads those intervals even when the original entry starts with a \texttt{GIT} range. Take a record with \texttt{versions: ["1.0"]}, a \texttt{GIT} range, and an \texttt{ECOSYSTEM} range covering [0, 2.0) and [3.0, 4.0). As published, the scanner reports only 1.0. After the split it also reports 3.5; 1.5 stays hidden, because the rewrite keeps the first interval in the original entry, behind the \texttt{GIT} range. After R2 it reports 1.0, 1.5 and 3.5, as the specification does. On the frozen snapshot this path reaches nothing: every one of the 98 hidden pairs of Section~\ref{sec:VI} lies in the first interval of its range (93 in single-interval ranges, the 5 dbt-core pairs in the first of two intervals). The null cell is a property of the data, not of the scanner. The other null cells agree with its source: the offline matcher sorts events before evaluating a range and loops over every entry for the package, so R1, R3 and R7 have nothing to act on. The sample produced no change in 4,097 package--release queries. Many of those queries share records, and many cannot exercise a given rewrite, so the result bounds the reach of such a defect only loosely and cannot exclude one confined to a rare layout.

\subsection{uv Keeps Content and Shows Order (E6)}\label{sec:VIII-B}

E6 drove \texttt{uv audit} from uv 0.13.7 against a loopback OSV service. Six installed releases from five records were each run under the original record, a byte-identical placebo and seven rewrites from five relation families (R1, R2, R3, R7, and R4 as a range split, an entry split and the merge R4m), once with JSON output and once with the default text output. The records are the four of Section~\ref{sec:VII-B} plus dbt-core's PYSEC-2024-66, which stores its events out of order and carries a \texttt{GIT} range. The extra rewrite, R4m, merges a package's entries into one entry with one range where they are identical apart from their ranges and \texttt{versions} lists, which are unioned (Wagtail's four lists hold 275, 14, 3 and 1 strings); Wagtail's entries qualify and Plone's do not. Every run used a fresh cache directory, and the service logged the SHA-256 of each body it served. In all 108 invocations (54 runs, each in two output formats) uv fetched the variant intended for it. Because uv delegates membership to the service, E6 tests fix extraction and what the user is shown, not membership.

uv collects every \texttt{fixed} event from every \texttt{ECOSYSTEM} range of every matching entry, in stored order, without sorting or removing duplicates, and silently skips fixed strings that are not PEP 440 versions (\nolinkurl{crates/uv-audit/src/service/osv.rs} at tag 0.13.7 \citep{uv2026}). The text output prints that list after ``Fixed in:''. For Wagtail 7.0.8 the published record yields \texttt{7.0.9, 7.3.4, 7.4.3, 8.0rc2}; reversing the entries yields \texttt{8.0rc2, 7.4.3, 7.3.4, 7.0.9}; duplicating them lists each version twice. Order changed in 3 of 3 probes rewritten by R1, 3 of 6 rewritten by R3, and 1 of 3 rewritten by each R4 split; R2 (1 probe) and R4m (2 probes) changed nothing; R7 listed every fixed version twice in 6 of 6. In this small sample, 108 invocations drawing on five records, the observed set of fixed versions was the same in every probe. \texttt{uv audit} in this release has no fix option, so nothing downstream picks one element of the list. These are presentation differences, not losses of declared information, although a reader who takes the first listed version as the fix would get a different answer after R1. The two Python auditors differ in opposite ways: pip-audit sorts the versions it keeps but loses some, while uv keeps all of them in whatever order the record stores. No stated contract fixes a display order, so uv's behaviour is a presentation difference, not a failure.

\subsection{The Matrix and Its Empty Cells}\label{sec:VIII-C}

Table~\ref{tab:18} in Appendix~\ref{app:B} gives the relation-by-consumer matrix, with the status and denominator of every cell. Each cell is either executed, with its denominator; not run but inferred from executed cells; applicable but not yet run; inapplicable, because the relation's contract preserves nothing there; or unavailable, because the consumer does not own the observable in the configuration tested. Of the seven relations, five (R1, R2, R3, R4 and R7) have executed evidence for at least one consumer. R5 is inapplicable at L3 and L4 and was not run at L2, and R6 was not run for any consumer.

Two groups of cells bear on the headline claims. First, the membership answers of pip-audit and uv come from the osv.dev service, which could not be reached, and the same holds for OSV-Scanner's online mode. In E3 and E4 those answers came from the specification evaluator instead, and in E6 the loopback service returned chosen records. The pip-audit results therefore show what its OSV backend does when membership is answered according to the specification; a later check found the same membership answers from the live service at the versions queried for the cases of Section~\ref{sec:I} (Section~\ref{sec:IX-A}). Second, R1 at pip-audit's decision layer is applicable but not run. E5 shows that R1 changes the extracted fix set for 1,912 of 2,579 rewritten pairs, and the resolver reads that set, but no experiment measured the decisions. No claim in this paper rests on that cell. R6 is applicable but not run for every consumer, R4m is applicable but not run for OSV-Scanner, and R5 is inapplicable at L3 and L4 and not run at L2; none of these supports or limits a headline claim.

\section{Where the Evidence Ends}\label{sec:IX}

\subsection{Alternative Explanations}\label{sec:IX-A}

\textbf{Could a faulty run explain the scanner result?} The original database and its byte-identical copy returned the same answers on all 41,117 queries. A fault shared by both copies, or variation that did not occur in these runs, would go undetected. The reordered database kept the content of every range object and \texttt{versions} list. The cited source lines explain the observed change, and the one-record test of Fig.~\ref{fig:2} reproduces it without the rest of the corpus.

\textbf{Could the replay itself have produced the decision changes?} The placebo runs found no variation on the tested inputs: the placebo arm reproduced every baseline decision and trace. That cannot exclude an error repeated in both copies. Every membership query in E4 was re-checked with OSV-Scanner, and the two queries on which the evaluator and the scanner disagree change no decision. E3 ran pip-audit's own command-line interface on controlled records and found the same direction of change as E4: losing fixed versions moved decisions to a newer branch or a skip, and restoring them moved decisions back toward the installed branch. Because E3 and E4 used different record contexts, this supports the direction of the effect, not command-line parity across E4; we did not compare every replay decision with an equivalent command-line run. None of these checks would catch an error shared by the evaluator and the replay design.

\textbf{Would the live service answer differently?} A check on November 20, 2026, at 04:41 Coordinated Universal Time (UTC) made sixteen read-only queries to the osv.dev API through the author's browser. At wagtail 7.0.8, 7.3.3 and 7.4.2 and at hydra-core 1.3.3, 1.4.0.dev9 and 1.3.6 the API returned the same advisory identifiers as the frozen evaluator (six at each Wagtail release; four, three and three for hydra-core), and it returned none at the releases proposed from them (wagtail 7.0.9, 7.3.4, 7.4.3 and 8.0rc2; hydra-core 1.4.0rc3 and 1.3.8). The ten advisories involved had the modified times recorded in the snapshot, and the API's full copy of GHSA-3vrh-m9w7-v94f matched the snapshot's in every field. So the live membership answers agree with the frozen ones at the queried versions. That is all the check establishes. E3 served one advisory at a time on purpose, wagtail 7.3.3 and 7.4.2 are not the 7.2 and 7.4 installed in E3, and no end-to-end pip-audit run against the live service was observed, so the check does not show what pip-audit would propose there. The same check found that the API reports all six E2 advisories for dbt-core 1.5.12, mlflow 2.11.5, datasette 1.0a20 and setuptools 75.3.4, although none of those releases is in its record's versions list and every one of those records still places its Git range first. Whether the service evaluates ranges at query time or serves precomputed answers, its answers for these releases agree with range evaluation, which OSV-Scanner 2.5.1's offline matcher skips. OSV-Scanner's online mode itself was not run.

\textbf{Does the rate reflect the choice of witness or a few packages?} Only partly. Taking the oldest or a hash-chosen release instead of the newest moved the rate by less than half a percentage point (Appendix~\ref{app:F-E4}); 101 of the 1,865 intervals are sensitive to the choice. Leaving out any one of the ten largest packages keeps the rate between 41.3\% and 56.8\%, and weighting packages equally gives 42.8\%.

\textbf{Is the E2 count specific to this snapshot?} Yes. The second-snapshot comparison (Section~\ref{sec:VI-C}) indicates that the count depends on how completely \texttt{versions} lists enumerate releases. The mechanism does not depend on the snapshot. How many releases it reaches depends on when each record was last enumerated, on which releases appear afterwards and on the scanner version; no forecast is made here.

\textbf{Was the analysis shaped after seeing results?} In part. The static model of the scanner was written after the behaviour had been observed, so its zero mismatches confirm the mechanism rather than predict it. E4's gate was changed after D6 failed its original gate (Appendix~\ref{app:F-E4}). E3's records were picked by hand. Against this, E4's frame is defined by the parser's effect on the input, and the change of gate is reported.

\subsection{Threats to Validity}\label{sec:IX-B}

\textbf{Construct.} The equivalences rest on a reading of the specification, and each is tied to its clause. A maintainer could argue that an entry carrying a \texttt{GIT} range is meant to be evaluated through Git alone, and the specification's recommendation to keep Git detail in a separate entry gives that view some support. Its membership rule and its pseudocode, which loop over every range, do not, and neither does the scanner's own doc comment. For fix extraction and decisions, which the specification does not define, only the derived contract of Section~\ref{sec:III-C} is claimed. A reader who rejects that contract can still read Section~\ref{sec:VII} as a measurement of how much pip-audit's decisions depend on record layout. The quoted clauses are from version 1.9.2 of the schema; the clauses the argument depends on read the same in every version the records declare (Section~\ref{sec:III-A}), while the guidance on separate Git entries dates from 1.9.1.

\textbf{Internal.} Release existence comes from the PyPI JSON API on November 18 and 19, 2026. A release deleted before then is invisible, and a release's first upload time is taken as its existence date.

\textbf{External.} The study covers one ecosystem, one aggregated snapshot plus one source snapshot, and three consumers, with OSV-Scanner in offline mode only. osv-detector shares the OSV-Scanner code pattern in source but was not run. Producers in other ecosystems use other layouts, and their consumers may fail under other relations.

\textbf{Statistical.} E4's rates are per witness in a designed frame and are not weighted by installations. Within the frame they are exact. The intervals describe dependence on which packages are in the frame. None of the reported variants says what happens across all releases of an interval at once.

\textbf{Adjudication.} The source check of Section~\ref{sec:VI-D} is exploratory, unblinded and performed by an AI assistant, and of its mappings only dbt-core 1.5.12 has been checked by a person, the author (Appendix~\ref{app:E}). It reports where the identified fix is absent, not whether a release is exploitable. The 78 open-range pairs are unchecked.

\textbf{Execution.} Who wrote, ran and checked the experiments is set out in Section~\ref{sec:IV-F}. Every number in the paper is produced by a script in the artifact, not typed by hand. The author's re-run of E2 and E4 (Section~\ref{sec:IV-E}) is not an independent replication, the AI-generated reviews are not independent verification, and no one outside the study has re-run an experiment.

\subsection{Status of the Frozen Adjudication Protocol}\label{sec:IX-C}

The project's adjudication protocol (v6, \nolinkurl{docs/R2_v6_FROZEN_sampling_protocol.md} in the artifact) records that an AI assistant drafted it and that its human judgments and blinded second review are outstanding. It prescribes a hash-ranked sample of at most 30 changed and 30 control advisory/package/release combinations, two blinded human reviewers working independently from the fix and the shipped code, a coverage record for every artifact, and labels with explicit unknowns. It has not been run. Under its categories, S1's nine fix-absent pairs would remain unlabelled until a human confirms them.

\section{Related Work}\label{sec:X}

\textbf{Is the advisory content right?} A long line of work asks whether vulnerability databases name the right versions. \citet{dong2019inconsistencies} extracted vulnerable software versions from Common Vulnerabilities and Exposures (CVE) summaries and third-party reports and compared them with the National Vulnerability Database (NVD); only 59.82\% of reports strictly matched. \citet{anwar2021cleaning} catalogued and repaired quality problems across NVD. V-SZZ \citep{bao2022vszz} traced vulnerability-inducing commits to refine affected version ranges and found spurious version information for 99 of 172 annotated CVEs. A 2025 benchmark of 1,128 C and C++ vulnerabilities evaluated 12 tools for identifying affected versions and found that none exceeds 45.0\% accuracy \citep{chen2025affected}. \citet{wu2024affectedlibs} study which libraries and ecosystems a vulnerability should be attributed to. All of these treat the advisory's content as the object of study. This paper holds content fixed and varies only its encoding: a perfectly accurate advisory can still produce different answers.

\textbf{Do composition-analysis tools agree?} \citet{imtiaz2021comparative} ran nine tools on one web application (43 Maven and 5 npm projects) and found that the count of reported vulnerable dependencies ranged from 17 to 332 for Maven and from 32 to 239 for npm; they identified the accuracy of each tool's vulnerability database as a key differentiator. \citet{zhao2023sca} evaluated Java composition-analysis tools end to end and report an average F1-score of 0.475 for vulnerability accuracy. \citet{dietrich2023blindspots} show blind spots caused by cloned and shaded code, and \citet{ponta2020detection} connect findings to code-level evidence of relevance. These comparisons attribute disagreement to differing databases, dependency resolution and reachability. In the design used here each comparison runs one consumer twice on the same records, apart from a rewrite that preserves membership under the specification or, in E4, the restored fixed versions.

\textbf{OSV data as ground truth.} \citet{mandl2026groundtruth} evaluate vulnerability detection across several ecosystems against ground truth derived from the OSV database. The E2 result shows why such ground truth needs its evaluator named and pinned: the same frozen records produce different membership in two evaluators that both claim to implement the OSV rules.

\textbf{PyPI security and remediation.} Alfadel et al. characterize vulnerabilities in 698 PyPI packages, including how long fixes take to appear \citep{alfadel2023python}, and study how developers of 2,904 JavaScript projects respond to Dependabot security pull requests \citep{alfadel2021dependabot}. The L4 measurements here concern the proposal a tool makes before any such pull request exists.

\textbf{Testing without an oracle.} The relations are metamorphic relations in the sense surveyed by \citet{segura2016survey} and \citet{chen2018metamorphic}: input transformations with a known effect on the output. \citet{segura2018restful} give reusable output patterns, such as equality and set relations, for metamorphic relations of RESTful web APIs; the relations here add OSV-specific preconditions and say which layer each one constrains. Differential testing \citep{mckeeman1998differential} is the closest alternative and is discussed in Section~\ref{sec:I}. The contribution here is to derive the relations from a data-format specification rather than from the program under test, so that one relation set applies to every consumer of the format, and to state for each relation which output it constrains.

\textbf{Practitioner reports.} The pip-audit behaviour measured at L3 was diagnosed publicly before this study. FaultMaven's pull request \#2367 \citep{faultmaven2026pr2367} traced lost stable fixed versions for litellm to the reassignment in pip-audit 2.10.1's OSV client and named the source line, and depfresh's pull request \#1 \citep{depfresh2026pr1} derives upgrade targets from full OSV records and PyPI releases. This paper claims no priority for the symptom or its mechanism. Its contribution there is the count over a frozen corpus and the measured effect on decisions, including effects that pass through other records. Keyword searches of the web and of the OSV-Scanner, osv-scalibr, osv-detector and pip-audit issue trackers on November 19, 2026 found no report of the OSV-Scanner range-order behaviour. Keyword searches can miss a report worded differently.

\section{Discussion and Conclusion}\label{sec:XI}

\subsection{Two Producers, Two Consumers, Crossed}\label{sec:XI-A}

For the five relation families executed here, results are reported within their stated preconditions and executions outside them are identified separately (Section~\ref{sec:VII-A}, Tables~\ref{tab:12} and~\ref{tab:18}); R5 and R6 were not run. Each observed failure is triggered by one producer's layout. GitHub's PyPI records carry no \texttt{GIT} ranges, so the early exit in OSV-Scanner 2.5.1's offline matcher never fires on them; it fires on PyPA's [\texttt{GIT}, \texttt{ECOSYSTEM}] entries. PyPA's records keep each package's fixed versions in one \texttt{ECOSYSTEM} range, which pip-audit reads in full; pip-audit loses fixes on GitHub's split records. A consumer tested only on one producer's layout would pass, and the defect appears when the other producer's layout arrives through the same aggregated feed. The specification's flexibility is the reason: every layout it permits is a layout every consumer must handle, and nothing in a consumer's own fixtures guarantees that it has met each one. The relations turn that open-ended obligation into a finite test that needs no judgement about vulnerability and can run over a whole corpus.

The OSV-Scanner defect is partly masked by the aggregator. When osv.dev ingests a record it enumerates the releases that exist at that moment into \texttt{versions}, which the scanner checks before the ranges. The defect therefore shows only for releases missing from that list, and 85 of the 87 releases found were published after their record was last modified. What a user's offline scan of a new release reports depends on when the aggregator last rewrote the record, not on the record's ranges.

\subsection{What a Correct Consumer Does}\label{sec:XI-B}

For membership the specification is explicit: evaluate every range of every entry, and skip a range that cannot be evaluated rather than treating it as a verdict. osv-scalibr's own guided-remediation matcher already does this. For fix extraction the specification is silent, so the following rests on the derived contract of Section~\ref{sec:III-C}. A deterministic policy that reads both membership and the declared fixed set gives the same decision for the same installed release whenever a rewrite preserves both inputs at every version its re-queries reach. Collecting every \texttt{fixed} event from every applicable entry and range, as uv does, makes pip-audit's extracted set equal to the declared set.

The re-query step pip-audit already performs limits the damage. It returns a candidate only when no advisory applies to it, so every proposal in the replays, in either arm, is a version that no frozen record marks as affected. What the lost fixed versions change is which unaffected version is proposed, and whether one is found at all. Outside TensorFlow, restoring them gives 385 witnesses that had no fix a listed final release and moves 134 proposals from another major version onto the installed one; counted over all 1,865 witnesses, proposals that leave the installed major version change only from 37.6\% to 35.7\%. The loss costs missed proposals and different targets. At every terminal target in the replays the frozen evaluator returned no applicable advisory; whether such a release is otherwise safe was not assessed, and a lower target may still be incompatible with a user's environment.

\subsection{Recommendations}\label{sec:XI-C}
\begin{itemize}
\item \textbf{Consumers.} Evaluate all ranges and entries, and skip what cannot be evaluated. Derive fixed versions from the whole record. Add the relations to the test suite: each valid record in the fixtures, rewritten by whichever of R1--R4, R6 and R7 apply to it, must give the same membership, and a consumer that extracts fixes should also give the same fix set. Fig.~\ref{fig:2} illustrates such a regression test, and the record of Section~\ref{sec:VIII-A} is a minimal example.
\item \textbf{The specification.} State as a requirement, not only through pseudocode, that the order of entries and ranges carries no meaning and that consumers must evaluate every range they can. Publish conformance vectors: pairs of equivalent records with the expected answers. Say whether \texttt{versions} entries match by exact string or by the ecosystem's version equality; today two careful implementations can differ on \texttt{v4.1.0}.
\item \textbf{Producers.} PyPA could place \texttt{GIT} ranges in a separate entry, as the specification recommends. That would hide the OSV-Scanner defect for new records without fixing it, and any producer change shifts which consumers break, so the consumers are where the fix belongs, which is where osv-scalibr has since placed it.
\item \textbf{Researchers.} Work that uses OSV data as ground truth should name and pin the evaluator, freeze the snapshot, record when its \texttt{versions} lists were last refreshed, and test the evaluator with the relations before trusting it.
\end{itemize}

\subsection{Conclusion}\label{sec:XI-D}

Equivalent OSV layouts affected two consumers at different stages, each through a different producer's layout. In OSV-Scanner 2.5.1's offline mode, range order changed which advisories were reported: a \texttt{GIT} range placed first hid the ecosystem range behind it. In pip-audit's OSV backend, with membership held fixed, the grouping of intervals changed which declared fixed versions were kept. In the five records tested, uv kept every declared fixed version; only order and repetition varied.

pip-audit does not settle on an upgrade one advisory at a time: for every advisory returned for the package it takes the earliest kept fix above the current query version, moves to the highest of these, and checks again from there. When another advisory is one whose fixed versions the parser has dropped, correcting the advisory under study can change nothing, leaving the package pointed to a later branch or skipped. A maintainer who wants to know whether a parsing fix is complete should therefore test the final decision: give the resolver every record a real query returns, once as published and once with the lost fixes restored in all records, and compare the proposed upgrades. In this replay, restoring only the selected advisory and restoring all returned advisories disagreed for 1,555 of 5,647 witnesses; in 69 of 511 controls, the proposal changed even though the selected advisory was parsed completely. None of these numbers depends on the exploratory source check (S1). The study measures proposals on a frozen snapshot, not installations or the security of deployed systems.

\FloatBarrier
\section*{Statements and Declarations}

\paragraph{Funding} The author received no funding for this work.

\paragraph{Competing interests} The author declares no competing interests. He reported the pip-audit defect studied in Section~\ref{sec:VII} to its maintainers and opened the pull request that would fix it \citep{pipaudit2026pr1147}; both are described under ethics and disclosure below.

\paragraph{Ethics approval and consent} Not applicable: no human participants or animals were involved.

\paragraph{Ethics and disclosure} No experiment installed or executed a package named in an advisory. Registry access was read-only retrieval of PyPI metadata. OSV-Scanner ran against local copies of public data, uv was served records by a loopback service, and pip-audit's service object was replaced in process. Release archives for the source check were downloaded from PyPI and read as archives; none was installed or run. No human subjects were involved.

\noindent The behaviours reported are correctness defects in security tools rather than exploitable vulnerabilities, but the OSV-Scanner behaviour causes missed advisories. The pip-audit behaviour was reported by email to a maintainer on November 16, 2026, and publicly in issue \#1146 \citep{pipaudit2026issue1146} on November 19, 2026; a maintainer acknowledged it as a bug the same day and invited a pull request. The author opened pull request \#1147 \citep{pipaudit2026pr1147}, which collects fixed versions across entries and ranges and adds regression tests; a maintainer reviewed it on November 24, 2026 and requested changes; as of December 20, 2026 it is open and unmerged, and no pip-audit release contains it. Its symptom had been described publicly earlier in the pull requests cited in Section~\ref{sec:X}. The early exit in OSV-Scanner's offline matcher (Section~\ref{sec:VI-A}) was removed upstream in osv-scalibr on December 6, 2026 (UTC), in commit \texttt{348577b} \citep{osvscalibr2026fix}, after this study's snapshot was taken. OSV-Scanner v2.8.0, tagged on December 17, 2026 \citep{osvscanner2026v280}, is built on an osv-scalibr revision that contains the change; releases up to v2.7.1, including the v2.5.1 studied here, retain the early exit. The same early exit was present in osv-detector at commit \texttt{98d5b2f}, its latest commit as of December 20, 2026. The author reported it to its maintainer, with a minimal reproduction, in osv-detector issue \#375 on December 20, 2026, and the maintainer removed it in commit \texttt{86ec281} (pull request \#384) on December 22, 2026 (UTC); no tagged release contained the change that day.

\paragraph{Data and code availability} The artifact folder holds the scripts and inputs for E1--E6, S1 and S1b and every result file they produced. E2 and E4 have been re-run offline from it three times, once by the author on his own computer (Section~\ref{sec:IV-E}); the other experiments have not been re-run from the folder. The author's comparison output, observation log and hand-trace printout are archived beside the folder in \nolinkurl{author_verification_2026-12-20.zip}. S1 re-fetches its release archives from PyPI and checks each against its recorded hash, and E6 also needs uv 0.13.7, which is not stored. The folder contains the frozen snapshot \citep{osvdev2026export}, whose sources osv.dev lists under Creative Commons Attribution (CC-BY) 4.0 and Apache 2.0; the OSV-Scanner binary; the pip-audit source; the 539 PyPI registry pages the runs read; the earlier tool kit's outputs for the E3 records (\nolinkurl{D1_cli_results.json}, which agree with \texttt{E3\_cli.json} on every decision); and \texttt{REPRODUCE.md}, which gives the exact commands, the expected hash of each output and the run-specific fields to ignore when comparing summaries. Only S1 (which re-fetches release archives), E6 (which needs uv 0.13.7) and the live check depend on material outside the folder.

\noindent Outputs produced before the frozen runs, which support Section~\ref{sec:VI-C} and Appendix~\ref{app:F}, are under \nolinkurl{results/supplementary/}: the second-snapshot run's changed pairs and summary, the record-by-record comparison of the two snapshots, the earlier D6 replay's summary and attribution, and the earlier replay's scanner-agreement file. They can be inspected and recounted but not re-run, because the converted second-snapshot input archive (SHA-256 \texttt{bf5ddc65...}) and that run's probe list were not preserved. The live check of Section~\ref{sec:IX-A} is recorded under results/supplementary/live\_check\_20261120/. Appendix~\ref{app:D} lists the main files with their hashes.

\noindent The exclusion flow of Table~\ref{tab:flow}, the paired arms of Table~\ref{tab:paired} and the PEP 440 re-run of Appendix~\ref{app:F-E4} were computed in this revision from the same frozen inputs and the saved witness rows; their scripts and outputs are archived with the folder as \nolinkurl{revision_2026-12-20.zip}.

\noindent The folder is archived at Zenodo \citep{garware2026artifact} under the persistent identifier \href{https://doi.org/10.5281/zenodo.25458241}{doi:10.5281/zenodo.25458241}.

\paragraph{AI use declaration} The use of AI systems in this study is described in Section~\ref{sec:IV-F}. The author reviewed the manuscript and accepts full responsibility for its content.

\paragraph{Author contributions} C.\,V. Garware is the sole author. He conceived the research question, chose the scope of the study, directed the AI-assisted work throughout, re-ran E2 and E4 on his own computer, ran the verification checks reported in Appendix~\ref{app:E}, read and approved the final manuscript, and is accountable for the paper. The contributions of AI systems are described in Section~\ref{sec:IV-F}.

\FloatBarrier
\appendix
\section{Per-Advisory Results of E2}\label{app:A}

Table~\ref{tab:17} lists the 16 advisories whose membership changes under R2 (Section~\ref{sec:VI-B}), the releases that gain each, and whether the range above those releases is bounded by a fix.
\begin{table}[H]
\caption{The 16 advisories whose membership changes under R2, the releases that gain each (lowest and highest; \nolinkurl{R2_flips.json} lists every one), and whether the range above them is bounded by a fix}
\label{tab:17}
\footnotesize
\begin{tabularx}{\textwidth}{@{}llLl@{}}
\toprule
\textbf{Advisory} & \textbf{Package} & \textbf{Releases that gain the advisory} & \textbf{Range above those releases}\\
\midrule
PYSEC-2023-154 & datasette & 29: 0.65.2--0.65.6 and 1.0a20--1.0a43 & Open: introduced 0, no fix\\
PYSEC-2012-19 & keystone & 8, from 27.0.2 to 30.0.0 & Open\\
PYSEC-2012-20 & keystone & The same 8 releases & Open\\
PYSEC-2012-18 & horizon & 10, from 25.1.2 to 27.0.0 & Open\\
PYSEC-2024-123 & pyload-ng & 9, from 0.5.0b3.dev94 to 0.5.0b3.dev102 & Open\\
PYSEC-2012-21 & nova & 5, from 31.3.1 to 34.0.0 & Open\\
PYSEC-2023-233 & exiv2 & 5, from 0.18.0 to 0.19.2 & Open\\
PYSEC-2023-178 & plone-rest & 2 (6.0.0a1, 6.0.0) & Open\\
PYSEC-2021-345 & rencode & 1 (1.0.9) & Open\\
PYSEC-2024-5 & case-utils & 1 (0.18.0) & Open\\
PYSEC-2024-72 & ekuiper & 8 builds, from 0.0.1.post18767826745 to 0.0.1.post43846397057 & Bounded by a fix\\
PYSEC-2024-66 & dbt-core & 5 (1.1.6, 1.2.7, 1.3.8, 1.4.10, 1.5.12) & Bounded\\
PYSEC-2025-17 & mlflow & 2 (2.11.5, 2.13.3) & Bounded\\
PYSEC-2025-52 & mlflow & 2 (2.11.5, 2.13.3) & Bounded\\
PYSEC-2024-244 & mlflow & 1 (2.11.5) & Bounded\\
PYSEC-2025-49 & setuptools & 2 (75.3.3, 75.3.4) & Bounded\\
\midrule
Total & 13 packages & 98 pairs (87 distinct releases) & 78 open, 20 bounded\\
\bottomrule
\end{tabularx}
\end{table}

\section{Relation-by-Consumer Matrix}\label{app:B}

Table~\ref{tab:18} gives the full matrix. Status of each cell: \textbf{Executed}, from a run, with its denominator; \textbf{Not run, inferred}, following from executed cells; \textbf{Applicable, not run}; \textbf{Inapplicable}, where the relation's contract preserves nothing (Table~\ref{tab:4}); \textbf{Unavailable}, where the consumer does not own the observable in the configuration tested.

``Not run, inferred'' cells follow because pip-audit's resolver reads only membership and its sorted fix list: for a valid record whose membership (answered here by the specification evaluator) and extracted set are unchanged at every query the resolver reaches, the resolver's input is unchanged. Membership for pip-audit and uv, and for OSV-Scanner's online mode, is \textbf{Unavailable}: those configurations delegate it to the osv.dev service, which the experiments could not reach; Section~\ref{sec:IX-A} reports a partial live check.
\begin{table}[H]
\caption{Relation-by-consumer matrix, with the status of every cell}
\label{tab:18}
\scriptsize
\setlength{\tabcolsep}{3pt}
\begin{tabularx}{\textwidth}{@{}P{1.75cm}LLLL@{}}
\toprule
\textbf{Relation} & \textbf{OSV-Scanner offline: advisories reported (L2)} & \textbf{pip-audit: fixed versions extracted (L3)} & \textbf{pip-audit: upgrade decision (L4)} & \textbf{uv: ``Fixed in'' list (L3, displayed)}\\
\midrule
R1 reverse entries & Executed: no change, 0 of 4,097 queries & Executed: \textbf{changes} for 1,912 of 2,579 rewritten pairs & Applicable, not run & Executed: order changes in 3 of 3 rewritten probes; set unchanged\\
\addlinespace
R2 \texttt{ECOSYSTEM} range first & Executed: \textbf{changes}, 98 release--advisory pairs over 41,117 releases (E2) & Executed: no change, 0 of 1,516 & Not run, inferred unchanged & Executed: unchanged (1 probe)\\
\addlinespace
R3 reverse events & Executed: no change, 0 of 4,097 & Executed: no change, 0 of 15,140 (0 of 15,114 in the domain) & Not run, inferred unchanged & Executed: order changes in 3 of 6 rewritten probes; set unchanged\\
\addlinespace
R4 split a range into ranges & Executed: no change, 0 of 4,097 & Executed: \textbf{changes} for 1,811 of 1,815 (1,810 of the 1,814 eligible) & Executed: \textbf{changes} for 2 of 4 decisions (E3), both to a skip & Executed: order changes in 1 of 3 rewritten probes; set unchanged\\
\addlinespace
R4 split a range into entries & Executed: no change on the sample; \textbf{changes} in a minimal record (Section~\ref{sec:VIII-A}) & Executed: \textbf{changes} for 1,812 of 1,815 (1,811 of the 1,814 eligible) & Executed: \textbf{changes} for 2 of 4 (E3) & Executed: order changes in 1 of 3; set unchanged\\
\addlinespace
R4 merge entries & Applicable, not run & Executed (E3 report): \textbf{changes} for 2 of 2 records, Wagtail 1~$\rightarrow$~4 fixed versions, Plone 1~$\rightarrow$~3 & Executed: \textbf{changes} for 5 of 7 (E3; Plone merged after normalization) & Executed: unchanged (2 probes)\\
\addlinespace
R5 ranges $\leftrightarrow$ \texttt{versions} list & Applicable, not run & Inapplicable: the rewrite removes declared fixes & Inapplicable & Inapplicable\\
\addlinespace
R6 unknown \nolinkurl{database_specific} key & Applicable, not run & Applicable, not run & Applicable, not run & Applicable, not run\\
\addlinespace
R7 duplicate entries & Executed: no change, 0 of 4,097 & Executed: no change, 0 of 15,373 & Not run, inferred unchanged & Executed: each fixed version listed twice in 6 of 6 probes\\
\bottomrule
\end{tabularx}
\end{table}

\section{Source-Check Audit Trail (S1)}\label{app:C}

S1 is exploratory and separate from the frozen adjudication protocol (Section~\ref{sec:IX-C}). It examined every bounded changed pair, unblinded, by searching the shipped code for the identified fix and the function it changes, with the preceding release of each branch and the named fixed release as controls. Every archive was retrieved from PyPI, its SHA-256 matched PyPI's digest, and for each changed release it covers every file PyPI holds (one wheel and one source distribution). \nolinkurl{S1_archive_manifest.tsv} lists each archive with its URL and full hash, and \nolinkurl{fetch_release_archives.py} retrieves and verifies them; PyPI does not allow a file name to be re-uploaded with different content. For each fix-absent release the file holding the function was compared with the preceding release of the branch, and every line the maintenance release changed was searched for the vulnerable feature's identifiers; for each fix-present release the fixed functions were compared with the named fixed release.

\textbf{PYSEC-2024-66 (dbt-core).} Fix evidence: dbt-labs/dbt-core 87ac4deb (a backport) and 3c82a029, whose change-log entry for the flag is dated April 22, 2024: the project flag \nolinkurl{require_explicit_package_overrides_for_builtin_materializations} gating imported materialization overrides, shipped in 1.6.14. Searched for that flag in \nolinkurl{dbt/contracts/project.py}, and for the function it changes, \nolinkurl{find_materialization_macro_by_name} in \nolinkurl{dbt/contracts/graph/manifest.py}. Table~\ref{tab:19} lists the archives examined.
\begin{table}[H]
\caption{Archives examined for PYSEC-2024-66 (dbt-core)}
\label{tab:19}
\scriptsize
\setlength{\tabcolsep}{3pt}
\begin{tabularx}{\textwidth}{@{}lLlcccc@{}}
\toprule
\textbf{Release} & \textbf{Archive} & \textbf{SHA-256 (prefix)} & \makecell{\textbf{Identified}\\\textbf{fix}} & \makecell{\textbf{Function}\\\textbf{examined}} & \makecell{\textbf{File identical}\\\textbf{to earlier}\\\textbf{release}} & \makecell{\textbf{Changed lines}\\\textbf{naming the}\\\textbf{feature}}\\
\midrule
1.1.6 & \nolinkurl{dbt_core-1.1.6-py3-none-any.whl} & \texttt{400524221de6} & Absent & Present & Yes & 0\\
1.1.6 & \nolinkurl{dbt_core-1.1.6.tar.gz} & \texttt{18bab9460336} & Absent & Present & Yes & 0\\
1.2.7 & \nolinkurl{dbt_core-1.2.7-py3-none-any.whl} & \texttt{f8cc6aa6d15a} & Absent & Present & Yes & 0\\
1.2.7 & \nolinkurl{dbt_core-1.2.7.tar.gz} & \texttt{96a8bf8527fe} & Absent & Present & Yes & 0\\
1.3.8 & \nolinkurl{dbt_core-1.3.8-py3-none-any.whl} & \texttt{e3fb738f2a6c} & Absent & Present & Yes & 0\\
1.3.8 & \nolinkurl{dbt_core-1.3.8.tar.gz} & \texttt{7d986f21b9d4} & Absent & Present & Yes & 0\\
1.4.10 & \nolinkurl{dbt_core-1.4.10-py3-none-any.whl} & \texttt{606dadb0e328} & Absent & Present & Yes & 0\\
1.4.10 & \nolinkurl{dbt_core-1.4.10.tar.gz} & \texttt{1b2ac3d1d95f} & Absent & Present & Yes & 0\\
1.5.12 & \nolinkurl{dbt_core-1.5.12-py3-none-any.whl} & \texttt{f86412156f8d} & Absent & Present & Yes & 0\\
1.5.12 & \nolinkurl{dbt_core-1.5.12.tar.gz} & \texttt{0eadb27d963b} & Absent & Present & Yes & 0\\
\bottomrule
\end{tabularx}
\end{table}

Controls: 1.1.5, 1.2.6, 1.3.7, 1.4.9 and 1.5.11 (earlier release of each branch), fix absent; 1.6.14 (named fixed release), fix present.

The flag defaults to false. With that default, 1.6.14 still lets an installed package override a built-in materialization and issues a deprecation warning; setting the flag to true refuses the override. The fix commits add both the flag and the check that reads it (Appendix~\ref{app:E}).

\textbf{PYSEC-2025-17 (mlflow).} Fix evidence: mlflow/mlflow 149c9e18, November 25, 2024: \texttt{minlength} on the signup form, shipped in 2.19.0. Searched for \texttt{name="password" minlength="4"} in \nolinkurl{mlflow/server/auth/__init__.py}, and for the function it changes, \texttt{signup}, in the same file. Table~\ref{tab:20} lists the archives examined.
\begin{table}[H]
\caption{Archives examined for PYSEC-2025-17 (mlflow)}
\label{tab:20}
\scriptsize
\setlength{\tabcolsep}{3pt}
\begin{tabularx}{\textwidth}{@{}lLlcccc@{}}
\toprule
\textbf{Release} & \textbf{Archive} & \textbf{SHA-256 (prefix)} & \makecell{\textbf{Identified}\\\textbf{fix}} & \makecell{\textbf{Function}\\\textbf{examined}} & \makecell{\textbf{File identical}\\\textbf{to earlier}\\\textbf{release}} & \makecell{\textbf{Changed lines}\\\textbf{naming the}\\\textbf{feature}}\\
\midrule
2.11.5 & \nolinkurl{mlflow-2.11.5-py3-none-any.whl} & \texttt{0f18bdb0587d} & Absent & Present & Yes & 0\\
2.11.5 & \nolinkurl{mlflow-2.11.5.tar.gz} & \texttt{237e2225f404} & Absent & Present & Yes & 0\\
2.13.3 & \nolinkurl{mlflow-2.13.3-py3-none-any.whl} & \texttt{84a3252b5a8f} & Absent & Present & Yes & 0\\
2.13.3 & \nolinkurl{mlflow-2.13.3.tar.gz} & \texttt{10741768232b} & Absent & Present & Yes & 0\\
\bottomrule
\end{tabularx}
\end{table}

Controls: 2.11.4 and 2.13.2 (earlier release of each branch), fix absent; 2.19.0 (named fixed release), fix present. Follow-up S1b (\nolinkurl{S1b_mlflow_create_user.py}): the named fixed release 2.19.0 (\texttt{875364a9c37d}) adds to the \texttt{create\_user} request handler in \nolinkurl{mlflow/server/auth/__init__.py} a check that rejects an empty username or password, which the cited commit does not contain. All four archives of 2.11.5 and 2.13.3 lack that check, and their \texttt{create\_user} handlers are byte-identical to those of 2.11.4 and 2.13.2. In every release examined, the store's \texttt{create\_user} validates the username and hashes the password without inspecting it.

\textbf{PYSEC-2025-52 (mlflow).} Fix evidence: mlflow/mlflow pull request \#15970, merged June 2, 2025: \nolinkurl{_validate_gateway_path}, shipped in 3.1.0. The record's \texttt{GIT fixed} commit 39a419b4 is a version-bump commit. Searched for \texttt{def \_validate\_gateway\_path(} in \nolinkurl{mlflow/server/handlers.py}, and for the function it changes, \nolinkurl{gateway_proxy_handler}. The archives are those listed for PYSEC-2025-17; all four lack the fix, contain the function, hold a \texttt{handlers.py} byte-identical to the earlier release, and change no line naming the feature. Controls: 2.11.4 and 2.13.2, fix absent; 3.1.0, fix present.

\textbf{PYSEC-2024-244 (mlflow).} Fix evidence: mlflow/mlflow f8d51e21, March 12, 2024, as shipped in 2.12.1: reject fragments and params in \texttt{artifact\_location}, and check the local artifact uniform resource identifier (URI). Searched for \texttt{if parsed\_artifact\_location.\allowbreak fragment or parsed\_artifact\_location.\allowbreak params:} and \texttt{if is\_local\_uri(\allowbreak run.info.\allowbreak artifact\_uri):} in \nolinkurl{mlflow/server/handlers.py}. Both 2.11.5 archives (\texttt{0f18bdb0587d}, \texttt{237e2225f404}) contain them, and their \texttt{\_validate\_source} and \texttt{\_create\_experiment} functions are byte-identical to 2.12.1's. Controls: 2.11.0, fix absent; 2.12.1, fix present.

\textbf{PYSEC-2025-49 (setuptools).} Fix evidence: as shipped in 78.1.1, download names sanitized by \nolinkurl{PackageIndex._sanitize}; the record's \texttt{GIT fixed} commit 250a6d17 adds a tmpdir check that 78.1.1 does not ship. Searched for \texttt{def \_sanitize(name):} and \texttt{name = cls.\_sanitize(} in \nolinkurl{setuptools/package_index.py}. The 75.3.3 archives (\texttt{4f198f37d405}, \texttt{22e8a8ef763e}) contain \texttt{\_sanitize} and \nolinkurl{_resolve_download_filename} byte-identical to 78.1.1's. The 75.3.4 archives (\texttt{2dd50a7f42dd}, \texttt{b4ea3f76e163}) contain the same \texttt{\_sanitize} and a \nolinkurl{_resolve_download_filename} that adds the tmpdir check. Controls: 75.3.2, fix absent; 78.1.1, fix present.

\textbf{PYSEC-2024-72 (ekuiper).} Fix evidence: lf-edge/ekuiper 1a9c7456, in the Go engine's Structured Query Language (SQL) handling; the PyPI distribution is the Python plugin library. All 16 archives of the 8 changed builds (a wheel and a source distribution each) contain Python files only (15--17 per archive) and no Go file, and every SHA-256 matches PyPI's digest.

\section{Artifact Manifest}\label{app:D}

Table~\ref{tab:21} lists the main scripts and result files, with the first 12 hexadecimal digits of their SHA-256.
\begin{table}[H]
\caption{Main scripts and result files in the artifact, with the first 12 hexadecimal digits of their SHA-256}
\label{tab:21}
\scriptsize
\setlength{\tabcolsep}{3pt}
\begin{tabularx}{\textwidth}{@{}P{4.1cm}LP{2.3cm}@{}}
\toprule
\textbf{File} & \textbf{Used for} & \textbf{SHA-256 prefix}\\
\midrule
\nolinkurl{REPRODUCE.md} & Exact commands and expected output hashes & \texttt{c8a91deb0e91}\\
\nolinkurl{inputs/PyPI_all_OSV.zip} & The frozen snapshot & \texttt{6b73630d52e7}\\
\nolinkurl{inputs/registry_pypi_json.zip} & The 539 PyPI registry pages E2 and E4 read & \texttt{c740502ddf41}\\
\nolinkurl{inputs/tools/osv-scanner_2.5.1_linux_amd64}, \nolinkurl{pip-audit-8894eb8.tar.gz} & The pinned scanner and pip-audit source & \texttt{f9f25499a2c8}, \texttt{fbb86a056ca5}\\
\nolinkurl{E1_census.py}, \nolinkurl{E1_census.json} & Section~\ref{sec:V} & \texttt{7adab5094139}, \texttt{979b6f78ee2f}\\
\nolinkurl{E2_R2_stepwise.py} & E2 driver & \texttt{bd39175a36a5}\\
\nolinkurl{R2_summary.json}, \nolinkurl{R2_flips.json} & Section~\ref{sec:VI-B} checks and the 98 changed pairs & \texttt{377de5dc6f17}, \texttt{99937fd73e6e}\\
\nolinkurl{adjudicate.py}, \nolinkurl{adjudication.json}, \nolinkurl{S1_archive_manifest.tsv} & Section~\ref{sec:VI-D} and Appendix~\ref{app:C} & \texttt{bfdc25296021}, \texttt{215860fb9c0c}, \texttt{540f7675e338}\\
\nolinkurl{S1b_mlflow_create_user.py}, \nolinkurl{S1b_mlflow_create_user.json} & PYSEC-2025-17 server-side check & \texttt{d64963e69424}, \texttt{696fb861c94f}\\
\nolinkurl{fetch_release_archives.py} & Retrieves and verifies the S1 archives & \texttt{3ca8b5106ed2}\\
\nolinkurl{docs/R2_v6_FROZEN_sampling_protocol.md} & The frozen v6 adjudication protocol & \texttt{ac0df1c31d12}\\
\nolinkurl{E3_cli.py}, \nolinkurl{E3_cli.json} & Section~\ref{sec:VII-B} command-line runs, with raw output & \texttt{411d956e5ba8}, \texttt{0a650f090fcc}\\
\nolinkurl{E3_replay_outcomes.py}, \nolinkurl{E3_replay_outcomes.json} & Appendix~\ref{sec:VII-C} registry re-check (the name predates the experiment numbering) & \texttt{add58a296d5d}, \texttt{5058ab03dad8}\\
\nolinkurl{E4_remediation_frame.py} & E4 replay & \texttt{fc509150944f}\\
\nolinkurl{D6_summary.json}, \nolinkurl{D6_witnesses.jsonl} & Section~\ref{sec:VII-D} tables, one row per witness (stored compressed; the hash is of the uncompressed file) & \texttt{4467de7da317}, \texttt{e8c001a69466}\\
\nolinkurl{E4b_robustness.py}, \nolinkurl{E4b_robustness.json} & Per-release, disputed-query, control-split and sensitivity results & \texttt{c10111b26cde}, \texttt{0cbed3039da5}\\
\nolinkurl{E4c_transitions.py}, \nolinkurl{E4c_transitions.json} & Paired outcomes, by witness and by distinct release & \texttt{6247b009ec1e}, \texttt{9784fbf5a76e}\\
\nolinkurl{E4d_witness_choice.py}, \nolinkurl{E4d_matcher_check.py}, \nolinkurl{E4d_summarize.py}, \nolinkurl{E4d_summary.json} & Choice of witness within each interval (Appendix~\ref{app:F-E4}) & \texttt{71017a360a9d}, \texttt{616290016953}, \texttt{dd339eeb44d7}, \texttt{759508f57642}\\
\nolinkurl{E4d_interval_overlap.py}, \nolinkurl{E4d_interval_overlap.json} & Interval-by-interval agreement of the three witness rules & \texttt{332a33bb0ad4}, \texttt{51a9e2d1cbd8}\\
\nolinkurl{E4e_disputed_e4d.py}, \nolinkurl{E4e_disputed_oldest.json}, \nolinkurl{E4e_disputed_sampled.json} & The limnoria query in the E4d runs & \texttt{34d143208ebe}, \texttt{603273465f0f}, \texttt{8ae7c01aedab}\\
\nolinkurl{E5_relation_matrix.py} & E5 parts A and B & \texttt{0d1496475745}\\
\nolinkurl{E5_partA.json}, \nolinkurl{E5B_report.json} & Table~\ref{tab:12}; Appendix~\ref{app:B} OSV-Scanner column & \texttt{457aa12aa51a}, \texttt{dabab39bcc13}\\
\nolinkurl{E6_uv.py}, \nolinkurl{E6_runs.json} & Appendix~\ref{app:B} uv column & \texttt{da15de09abbe}, \texttt{cd0653cc459c}\\
\nolinkurl{minrepro_R4e.py} & Section~\ref{sec:VIII-A} one-record test & \texttt{fbced8ddc64c}\\
\nolinkurl{regenerate_headlines.py}, \nolinkurl{headlines.json}, \nolinkurl{crosswalk.tsv} & Headline counts recomputed from raw rows, with the rows behind each & \texttt{2fe8d9d696f1}, \texttt{7f80dd16e569}, \texttt{71048593f763}\\
\nolinkurl{compare_rerun.py}, \nolinkurl{rerun_comparison.json}, \nolinkurl{reproduce_offline_comparison.json} & The two re-runs of E4 and E2 compared with the files above & \texttt{dd1b298bc235}, \texttt{8474430fe57a}, \texttt{296c30a3bddd}\\
\nolinkurl{revision_2026-12-20.zip} (archived beside the folder) & Tables~\ref{tab:flow}, \ref{tab:paired} and~\ref{tab:releasesplit}, the PEP 440 re-run, the counts added in this revision and the redrawn figures & \texttt{48779df6e667}\\
\nolinkurl{author_verification_2026-12-20.zip} (archived beside the folder) & The author's re-run comparison, observation log and hand-trace printout (Section~\ref{sec:IV-E}, Appendix~\ref{app:E}) & \texttt{5265895096fc}\\
\bottomrule
\end{tabularx}
\end{table} \texttt{SHA256SUMS.txt} in the artifact folder lists every file with its full hash.

Added under \nolinkurl{results/supplementary/}, with a README giving provenance: the second-snapshot outputs (\nolinkurl{R2_flips.json} with 184 rows, \nolinkurl{R2_summary.json}, \nolinkurl{R2_fetch_log.json}, \nolinkurl{R2_model_mismatches.json}); \nolinkurl{COHORT_DIFF_vs_preview.json}, the record-by-record comparison of the two snapshots (SHA-256 prefix \texttt{dbee44e6f58c}); the D6 attribution files (\nolinkurl{D6_attribution_summary.json}, \texttt{a718460bd4dc}); the earlier D6 replay's summary and report (\nolinkurl{D6_summary.json}, \texttt{68e62e8c9dd3}); and the earlier replay's scanner-agreement file (\nolinkurl{D5_agreement.json}, \texttt{772823768240}). Not preserved: the converted second-snapshot input archive and that run's probe list.

\raggedbottom
\section{Author Verification}\label{app:E}

The author checked the study in two rounds: three checks of saved evidence on November 20, 2026 (Table~\ref{tab:22}), and a re-run of E2 and E4 with two hand traces on December 20, 2026 (Table~\ref{tab:authorrerun}).

On November 20, 2026, between 12:00 and 12:07 a.m. Eastern Standard Time (EST), the author ran the three checks of the project's verification sheet on his own Windows computer (Python 3.14.3). Each check reads saved results, source files or release archives; none re-runs an experiment. He worked in a fresh copy of the artifact folder on a separate drive, ran every Python command in isolated mode (\texttt{-I}), and read the downloaded release archives as zip files without installing them. Claude supplied the commands; the author ran every one, and the outputs reported in Table~\ref{tab:22} are his.
\begin{table}[H]
\caption{Verification checks run by the author on November 20, 2026, grouped by the three checks of the verification sheet}
\label{tab:22}
\scriptsize
\setlength{\tabcolsep}{3pt}
\begin{tabularx}{\textwidth}{@{}P{1.8cm}LLP{1.9cm}c@{}}
\toprule
\textbf{Check (time, EST)} & \textbf{What was run} & \textbf{Output} & \textbf{Paper's claim} & \textbf{Agrees}\\
\midrule
\multicolumn{5}{@{}l}{\textit{Check 1: artifact integrity}}\\
Artifact integrity (12:00) & SHA-256 of every file listed in \nolinkurl{SHA256SUMS.txt} & 96 files, 0 mismatches & The folder is the artifact described & Yes\\
\addlinespace
\multicolumn{5}{@{}l}{\textit{Check 2: the E3 Wagtail result, from saved rows and source}}\\
E3 recount (12:01) & The 15 comparisons and four control arms read from \nolinkurl{E3_cli.json} & 63 rows; 9 of 15 comparisons changed; the four control arms agree for 11 of 11 releases & 9 of 15; controls identical (Table~\ref{tab:13}) & Yes\\
\addlinespace
Wagtail record (12:01) & GHSA-3vrh-m9w7-v94f read from the snapshot zip & Zip SHA-256 \texttt{6b73630d52e7...}; four entries [0, 7.0.9), [7.1, 7.3.4), [7.4, 7.4.3), [8.0rc1, 8.0rc2), identical apart from ranges and versions & Table~\ref{tab:1}; the R4 precondition & Yes\\
\addlinespace
Wagtail decisions (12:02) & E3 rows for 7.0.8, arms P and M(P) & P: upgrade to 8.0rc2, fix list [8.0rc2], 7.0.8 affected and 8.0rc2 not; M(P): upgrade to 7.0.9, all four fixes, 7.0.8 affected and 7.0.9 not & Table~\ref{tab:1} & Yes\\
\addlinespace
pip-audit source (12:03) & \nolinkurl{pip_audit/_service/osv.py}, lines 125--152, read from the pinned source archive & Fix list reset per advisory (line 130), assigned per entry (line 144), loop left after the first ECOSYSTEM range (line 147) & Section~\ref{sec:VII-A} & Yes\\
\addlinespace
\multicolumn{5}{@{}l}{\textit{Check 3: the dbt-core source mapping}}\\
dbt-core archives (12:03) & Wheels of 1.5.11, 1.5.12 and 1.6.14 fetched from PyPI and hash-checked & All three match the manifest & Appendix~\ref{app:C} & Yes\\
\addlinespace
dbt-core mapping (12:04) & Flag and function searched inside the wheels & Flag absent in 1.5.11 and 1.5.12, present in 1.6.14; \nolinkurl{find_materialization_macro_by_name} present in 1.5.12; \nolinkurl{manifest.py} identical in 1.5.11 and 1.5.12 (SHA-256 \texttt{1cf0de7b3664}) & Section~\ref{sec:VI-D}, Appendix~\ref{app:C} & Yes\\
\addlinespace
Fix commits (12:07) & Commits 87ac4deb and 3c82a029 viewed on GitHub & Both add the flag, defaulting to false, and the check that reads it in \nolinkurl{find_materialization_macro_by_name} & Appendix~\ref{app:C} & Yes\\
\bottomrule
\end{tabularx}
\end{table}

On December 20, 2026, the author re-ran E4 and E2 on his laptop (Ubuntu 24.04 under WSL2, GCC build of Python 3.13.18) from the archived folder, typing the commands of \texttt{REPRODUCE.md} and following step-by-step instructions written by Claude, and compared the outputs with the artifact's \nolinkurl{compare_rerun.py}. He then traced two saved results by hand from the advisory records, using \nolinkurl{author_trace_check.py} to print the records and saved traces. The hand traces were made after the saved results had been seen, so they confirm the reasoning behind those results rather than predict them. Table~\ref{tab:authorrerun} gives what he observed; his observation log and the comparison output are in \nolinkurl{author_verification_2026-12-20.zip}.
\begin{table}[H]
\caption{The author's re-run and hand traces of December 20, 2026}
\label{tab:authorrerun}
\scriptsize
\setlength{\tabcolsep}{3pt}
\begin{tabularx}{\textwidth}{@{}P{1.8cm}LLP{1.9cm}c@{}}
\toprule
\textbf{Check (time, EST)} & \textbf{What was run} & \textbf{Output} & \textbf{Paper's claim} & \textbf{Agrees}\\
\midrule
Artifact integrity & MD5 of the archive; SHA-256 of every file in \nolinkurl{SHA256SUMS.txt} & MD5 \texttt{ae6ffa1d...}; all files match & The folder is the artifact described & Yes\\
\addlinespace
E4 re-run (16:26--16:53) & \nolinkurl{E4_remediation_frame.py} as in \texttt{REPRODUCE.md} & Finished normally; witness file, report and excluded-record list byte-identical (witness file SHA-256 \texttt{e8c001a69466}). Summary file differs in seven fields: six run-specific and the interpreter build string (Clang build originally, GCC build here); no result field differs & Section~\ref{sec:VII-D} & Yes\\
\addlinespace
E2 re-run (17:02--18:24) & \nolinkurl{E2_R2_stepwise.py}, prepare, scan and report & Finished normally; changed pairs (SHA-256 \texttt{99937fd73e6e}), model-mismatch list, probe list and release data byte-identical; summary and metadata differ only in run-specific fields & Section~\ref{sec:VI} & Yes\\
\addlinespace
hydra-core 1.3.3, E4 control (hand trace) & The rule of Section~\ref{sec:VII-A} applied query by query to the seven records involved & Published and selected-record path 1.3.3, 1.4.0.dev9, 1.4.0rc3; all-record path 1.3.3, 1.3.6, 1.3.8; the paths split at the second query, moved by GHSA-c3wx-c55w-pxjq, whose earlier fix pip-audit drops; the selected advisory has one entry and one fix & Section~\ref{sec:I} & Yes\\
\addlinespace
dbt-core 1.5.12, E2 (hand trace) & PYSEC-2024-66 read from the snapshot & 1.5.12 lies in the ECOSYSTEM interval [0, 1.6.14) and is not in the \texttt{versions} list; only the layout with the ECOSYSTEM range first reports the advisory & Section~\ref{sec:VI-A} & Yes\\
\bottomrule
\end{tabularx}
\end{table}

These checks examine parts of the paper's claims in detail. E1, E3, E5 and E6 have not been re-run by the author, and his re-run is not an independent replication (Section~\ref{sec:IV-E}).

\section{Earlier Runs and Replay Checks}\label{app:F}

This appendix gives the history of the replay design and the checks behind E4 that Section~\ref{sec:VII-D} summarizes.

\subsection{Where the OSV-Scanner Effect First Appeared}\label{sec:VI-E}

The effect surfaced as a validation failure. An earlier replay (D6) required its own membership evaluator and OSV-Scanner to return identical advisory sets on every query; 9 of 1,580 distinct queries disagreed, covering 237 advisory--version pairs. Testing each pair against a one-record database in both layouts attributed 236 to range order. The remaining pair, jupyter-server-proxy 4.1.0 under PYSEC-2024-236, was an error in the replay: its \texttt{versions} list contains the repository tag \texttt{v4.1.0}, which the replay had normalized to \texttt{4.1.0}, although both ecosystem intervals exclude that release. Six of the nine queried strings, all taken from advisory lists, are not PyPI releases (django 0.91.0 and 0.96.0, moin 1.7 and 1.7.0, keystone 11.0.0, tensorflow-cpu 2.0.0). The corrected design of Section~\ref{sec:VII-D} uses only registry releases, and among its 1,976 distinct queries exactly two show the range-order effect: datasette 1.0a20 and nova 34.0.0, both listed in Appendix~\ref{app:A}.

\subsection{An Earlier Discrepancy-Selected Replay, Re-Checked}\label{sec:VII-C}

An earlier replay (D2--D5) selected 247 witnesses from the 1,907 lossy pairs because their first upgrade candidate was already known to differ. Restoring the dropped fixed versions in the selected record changed 73 decisions; restoring them in every record changed 176, a superset of the 73. Five orders of returned records gave identical decisions, and OSV-Scanner agreed with the replay's advisory sets on all 346 distinct queries the arms reached. Because of the selection, 176 of 247 describes that sample and is not a rate.

Re-checking the sample against PyPI shows why witnesses must be registry releases. PyPI lists no file uploaded by the cutoff for 13 of the 247 witnesses, including \texttt{keystonemiddleware 0} and \texttt{ironic 0.0}, strings taken from advisory events, which are not releases. On the 234 registry-verified witnesses the two arms change 70 and 173 decisions. Table~\ref{tab:14} gives the outcome classes over all 247.
\begin{table}[tbp]
\caption{Outcome classes in the discrepancy-selected replay (247 witnesses)}
\label{tab:14}
\footnotesize
\setlength{\tabcolsep}{4pt}
\begin{tabularx}{\textwidth}{@{}Lrrrrr@{}}
\toprule
\textbf{Arm} & \makecell[r]{\textbf{Proposals}\\\textbf{(skips)}} & \makecell[r]{\textbf{Leave the}\\\textbf{installed major}\\\textbf{version}} & \makecell[r]{\textbf{Pre-release}\\\textbf{target}} & \makecell[r]{\textbf{Stay on the}\\\textbf{installed}\\\textbf{minor line}} & \makecell[r]{\textbf{Target not}\\\textbf{on PyPI at}\\\textbf{cutoff}}\\
\midrule
As published & 147 (100) & 114 & 21 & 0 & 9\\
Fixed versions restored in every record & 203 (44) & 94 & 6 & 36 & 10\\
\bottomrule
\end{tabularx}
\end{table}

All 120 target switches move to a lower release, 69 of them to a lower major version, and 56 skips become proposals; no proposal becomes a skip. Targets missing from PyPI (for example \texttt{frappe 15.55.0} and \texttt{saleor 3.11.12}) are fixed versions that advisories declare but PyPI does not list at the cutoff, so a fix run could not install them from PyPI.

\subsection{E4: Choice of Witness and Validation}\label{app:F-E4}

\textbf{Choice of witness (E4d).} E4's rates take the newest eligible release in each interval. E4d repeated E4 unchanged except for that choice: once with the oldest eligible release, and once with the release whose SHA-256 of advisory, package, interval and release ranks lowest. The oldest choice replaces 1,686 of the 1,865 witnesses outside TensorFlow and the hashed choice 1,407; the intervals are the same. Both runs pass E4's scanner check (1,370 and 2,290 distinct queries); the hashed run's check was completed in a separate process because the scanner ran out of memory inside the run, and the same separate check reproduces E4's own result exactly. The witness-weighted rate hardly moves: 973 changed (52.2\%; 33.5--66.1\%) with the oldest release and 987 (52.9\%; 32.9--68.9\%) with the hashed one. Package-weighted, the three rules give 43.3\%, 43.0\% and 42.8\%; restoring only the selected record changes 10.0\%, 10.1\% and 11.0\%. The per-release share moves more, because the oldest release of a package often stands for several of its intervals: 308 of 663 distinct releases change with the oldest choice (46.5\%) and 670 of 1,307 with the hashed choice (51.3\%).

Interval by interval, 1,764 of the 1,865 intervals (94.6\%) have the same status under all three rules: 930 change under all three and 834 under none. The remaining 101 are sensitive to the choice of witness. Pairwise, the newest and oldest rules disagree on 95 intervals although their totals differ by only nine, and the newest and hashed rules disagree on 43 although their totals differ by five (the oldest and hashed rules disagree on 64): the stable totals hide changes in both directions, and they cover only the three rules tried. This agreement concerns only whether the decision changed. The witnesses differ between rules, so the proposed targets differ too, and agreement on change says nothing about agreement on the exact target.

\textbf{Validation.} Every distinct membership query the arms reached (1,976) was re-run through OSV-Scanner, which matched the model of its own control flow on all of them. This tests the model's account of the scanner. The specification evaluator answered the same 1,976 queries and differed from the scanner on two, datasette 1.0a20 and nova 34.0.0, both range-order cases from Section~\ref{sec:VI}. Six witnesses, all outside TensorFlow, reach one of these two queries; re-run with the scanner's answers in place of the evaluator's, each of the six is a skip in every arm, so the headline is 982 of 1,865 under either answer, and 982 of 1,859 with the six excluded. Neither comparison would catch an error that the evaluator, the replay and the scanner model share. The placebo arm reproduced the baseline decision and trace for all 6,158 witnesses (5,647 lossy and 511 control). Reversing the order of returned records changed one decision's spelling but not its value (pip 19.1.1: \texttt{26.2.0} versus \texttt{26.2}). The 247 witnesses of Appendix~\ref{sec:VII-C} reproduce exactly under the corrected evaluator. Matching \texttt{versions} entries by PEP 440 equality instead of exact strings would change membership for 4 of the 6,158 witnesses (one lossy, three control); re-running those four with PEP 440 matching leaves every decision in every arm unchanged.

\textbf{Disputed query in the witness-choice runs (limnoria).} Each E4d run has one query on which the evaluator and the scanner differ: limnoria under PYSEC-2019-102, again because a \texttt{GIT} range comes first. In each run a single witness reaches that query, and it is a control witness. With the scanner's answer substituted, all its decisions stay the same (E4e).

\textbf{A change of gate.} E4 corrects an earlier run (D6) whose gate required the evaluator and OSV-Scanner to agree on every query; it failed on 9 queries, which led to the range-order finding (Appendix~\ref{sec:VI-E}). After that failure three things changed: witnesses became registry releases, \texttt{versions} matching became exact-string, and the gate became agreement between the scanner and the model of its control flow, with evaluator--scanner differences reported separately. The old gate required evaluator and scanner to agree; the new one requires scanner and model to agree, and validates a narrower proposition, that the scanner behaves as its code is understood. The two remaining disagreements change no decision.

\bibliographystyle{spbasic}
\bibliography{references}

\begin{thebibliography}{36}
\providecommand{\natexlab}[1]{#1}
\providecommand{\url}[1]{{#1}}
\providecommand{\urlprefix}{URL }
\expandafter\ifx\csname urlstyle\endcsname\relax
  \providecommand{\doi}[1]{DOI~\discretionary{}{}{}#1}\else
  \providecommand{\doi}{DOI~\discretionary{}{}{}\begingroup
  \urlstyle{rm}\Url}\fi
\providecommand{\eprint}[2][]{\url{#2}}

\bibitem[{Alfadel et~al.(2021)Alfadel, Costa, Shihab, and
  Mkhallalati}]{alfadel2021dependabot}
Alfadel M, Costa DE, Shihab E, Mkhallalati M (2021) On the use of {Dependabot}
  security pull requests. In: Proceedings of the IEEE/ACM 18th International
  Conference on Mining Software Repositories (MSR), pp 254--265,
  \doi{10.1109/MSR52588.2021.00037}

\bibitem[{Alfadel et~al.(2023)Alfadel, Costa, and Shihab}]{alfadel2023python}
Alfadel M, Costa DE, Shihab E (2023) Empirical analysis of security
  vulnerabilities in {Python} packages. Empirical Software Engineering
  28(3):59, \doi{10.1007/s10664-022-10278-4}

\bibitem[{{Anthropic}(2026)}]{anthropic2026claude}
{Anthropic} (2026) {Claude, model Claude Opus 5.5}.
  \url{https://www.anthropic.com/claude}

\bibitem[{Anwar et~al.(2021)Anwar, Abusnaina, Chen, Li, and
  Mohaisen}]{anwar2021cleaning}
Anwar A, Abusnaina A, Chen S, Li F, Mohaisen D (2021) Cleaning the {NVD}:
  Comprehensive quality assessment, improvements, and analyses. In: Proceedings
  of the 51st Annual IEEE/IFIP International Conference on Dependable Systems
  and Networks, Supplemental Volume (DSN-S), pp 1--2,
  \doi{10.1109/DSN-S52858.2021.00011}

\bibitem[{Bao et~al.(2022)Bao, Xia, Hassan, and Yang}]{bao2022vszz}
Bao L, Xia X, Hassan AE, Yang X (2022) {V-SZZ}: Automatic identification of
  version ranges affected by {CVE} vulnerabilities. In: Proceedings of the 44th
  International Conference on Software Engineering (ICSE), pp 2352--2364,
  \doi{10.1145/3510003.3510113}

\bibitem[{Chen et~al.(2018)Chen, Kuo, Liu, Poon, Towey, Tse, and
  Zhou}]{chen2018metamorphic}
Chen TY, Kuo FC, Liu H, Poon PL, Towey D, Tse TH, Zhou ZQ (2018) Metamorphic
  testing: A review of challenges and opportunities. ACM Computing Surveys
  51(1):1--27, \doi{10.1145/3143561}

\bibitem[{Chen et~al.(2025)Chen, Liu, Cao, Xiao, Cai, Li, Shi, Sun, Chen, and
  Huo}]{chen2025affected}
Chen X, Liu C, Cao J, Xiao Y, Cai X, Li Y, Shi J, Sun T, Chen H, Huo W (2025)
  {Vulnerability-affected versions identification: How far are we?}
  arXiv:2509.03876

\bibitem[{Coghlan and Stufft(2013)}]{pep440}
Coghlan A, Stufft D (2013) {PEP 440 -- Version identification and dependency
  specification}. \url{https://peps.python.org/pep-0440/}

\bibitem[{{depfresh}(2026)}]{depfresh2026pr1}
{depfresh} (2026) {Pull request \#1, merged October 30, 2026}.
  \url{https://github.com/helios-sc/depfresh/pull/1}

\bibitem[{Dietrich et~al.(2024)Dietrich, Rasheed, Jordan, and
  White}]{dietrich2023blindspots}
Dietrich J, Rasheed S, Jordan A, White T (2024) On the security blind spots of
  software composition analysis. In: Proceedings of the 2024 Workshop on
  Software Supply Chain Offensive Research and Ecosystem Defenses (SCORED '24),
  ACM, pp 77--87, \doi{10.1145/3689944.3696165}

\bibitem[{Dong et~al.(2019)Dong, Guo, Chen, Xing, Zhang, and
  Wang}]{dong2019inconsistencies}
Dong Y, Guo W, Chen Y, Xing X, Zhang Y, Wang G (2019) Towards the detection of
  inconsistencies in public security vulnerability reports. In: Proceedings of
  the 28th USENIX Security Symposium,
  \urlprefix\url{https://www.usenix.org/conference/usenixsecurity19/presentation/dong}

\bibitem[{{FaultMaven}(2026)}]{faultmaven2026pr2367}
{FaultMaven} (2026) {Pull request \#2367, merged October 27, 2026}.
  \url{https://github.com/FaultMaven/faultmaven/pull/2367}

\bibitem[{Garware(2026)}]{garware2026artifact}
Garware CV (2026) {Artifact for ``Same Advisory, Different Answer: Encoding
  Equivalence Failures in OSV Vulnerability Consumers''}. Zenodo,
  \url{https://doi.org/10.5281/zenodo.25458241}

\bibitem[{Imtiaz et~al.(2021)Imtiaz, Thorn, and
  Williams}]{imtiaz2021comparative}
Imtiaz N, Thorn S, Williams L (2021) A comparative study of vulnerability
  reporting by software composition analysis tools. In: Proceedings of the 15th
  ACM/IEEE International Symposium on Empirical Software Engineering and
  Measurement (ESEM), pp 1--11, \doi{10.1145/3475716.3475769}

\bibitem[{Jones(2026)}]{osvscalibr2026fix}
Jones G (2026) {fix(osvlocal): don't skip ``affected'' entries entirely just
  because they have a {GIT} range, osv-scalibr commit 348577b, December 6, 2026
  (UTC)}.
  \url{https://github.com/google/osv-scalibr/commit/348577b7ef16a2acc7675a74ee1331e80f50c760}

\bibitem[{Mandl et~al.(2026)Mandl, Mandl, H{\"a}usl, and
  Auch}]{mandl2026groundtruth}
Mandl P, Mandl P, H{\"a}usl M, Auch M (2026) {A ground-truth-based evaluation
  of vulnerability detection across multiple ecosystems}. arXiv:2604.21111

\bibitem[{McKeeman(1998)}]{mckeeman1998differential}
McKeeman WM (1998) Differential testing for software. Digital Technical Journal
  10(1):100--107

\bibitem[{{OpenAI}(2026{\natexlab{a}})}]{openai2026chatgpt}
{OpenAI} (2026{\natexlab{a}}) {ChatGPT, model 6.2 Astra}.
  \url{https://chatgpt.com}

\bibitem[{{OpenAI}(2026{\natexlab{b}})}]{openai2026codex}
{OpenAI} (2026{\natexlab{b}}) {Codex}. \url{https://openai.com/codex}

\bibitem[{{OpenSSF}(2026)}]{openssf2026osvschema}
{OpenSSF} (2026) {OSV schema, version 1.9.2 (October 13, 2026), commit
  89db6a04}.
  \url{https://github.com/ossf/osv-schema/blob/89db6a04b571afc66d874c8a161df1949d492778/docs/schema.md}

\bibitem[{{osv-detector}(2026)}]{osvdetector2026}
{osv-detector} (2026) {osv-detector, commit 98d5b2f}.
  \url{https://github.com/G-Rath/osv-detector}

\bibitem[{{osv-scalibr}(2026)}]{osvscalibr2026}
{osv-scalibr} (2026) {osv-scalibr, commit 23fa66ca; main branch at dba5b796}.
  \url{https://github.com/google/osv-scalibr}

\bibitem[{{OSV-Scanner}(2026{\natexlab{a}})}]{osvscanner2026v280}
{OSV-Scanner} (2026{\natexlab{a}}) {OSV-Scanner v2.8.0, tagged December 17,
  2026; built on osv-scalibr revision 5246807f6ff8}.
  \url{https://github.com/google/osv-scanner/releases/tag/v2.8.0}

\bibitem[{{OSV-Scanner}(2026{\natexlab{b}})}]{osvscanner2026}
{OSV-Scanner} (2026{\natexlab{b}}) {OSV-Scanner, version 2.5.1, commit c84fa45;
  also v1.9.2 and v2.0.0}. \url{https://github.com/google/osv-scanner}

\bibitem[{{osv.dev}(2026)}]{osvdev2026export}
{osvdev} (2026) {PyPI ecosystem export (all.zip), retrieved November 16, 2026,
  SHA-256 6b73630d52e79c45ddc993de802dd5cda2f9042cec006b81f987b81a0345f32a}.
  \url{https://osv-vulnerabilities.storage.googleapis.com/PyPI/all.zip}

\bibitem[{{pip-audit}(2026)}]{pipaudit2026}
{pip-audit} (2026) {pip-audit, version 2.10.1, commit 8894eb8}.
  \url{https://github.com/pypa/pip-audit}

\bibitem[{Ponta et~al.(2020)Ponta, Plate, and Sabetta}]{ponta2020detection}
Ponta SE, Plate H, Sabetta A (2020) Detection, assessment and mitigation of
  vulnerabilities in open source dependencies. Empirical Software Engineering
  25(5):3175--3215, \doi{10.1007/s10664-020-09830-x}

\bibitem[{{pypa/pip-audit}(2026{\natexlab{a}})}]{pipaudit2026issue1146}
{pypa/pip-audit} (2026{\natexlab{a}}) {Issue \#1146: Bug: OSV backend drops
  fixed versions across affected entries, opened November 19, 2026}.
  \url{https://github.com/pypa/pip-audit/issues/1146}

\bibitem[{{pypa/pip-audit}(2026{\natexlab{b}})}]{pipaudit2026pr1147}
{pypa/pip-audit} (2026{\natexlab{b}}) {Pull request \#1147: Fix/OSV preserve
  multibranch fixes, opened November 19, 2026; open as of December 20, 2026}.
  \url{https://github.com/pypa/pip-audit/pull/1147}

\bibitem[{{Python Packaging Authority}(2026)}]{pypa2026advisorydb}
{Python Packaging Authority} (2026) {Python Packaging Advisory Database, commit
  58e404c}. \url{https://github.com/pypa/advisory-database}

\bibitem[{Segura et~al.(2016)Segura, Fraser, Sanchez, and
  Ruiz-Cort{\'e}s}]{segura2016survey}
Segura S, Fraser G, Sanchez AB, Ruiz-Cort{\'e}s A (2016) A survey on
  metamorphic testing. IEEE Transactions on Software Engineering
  42(9):805--824, \doi{10.1109/TSE.2016.2532875}

\bibitem[{Segura et~al.(2018)Segura, Parejo, Troya, and
  Ruiz-Cort\'{e}s}]{segura2018restful}
Segura S, Parejo JA, Troya J, Ruiz-Cort\'{e}s A (2018) Metamorphic testing of
  {RESTful} {Web} {APIs}. IEEE Transactions on Software Engineering
  44(11):1083--1099, \doi{10.1109/TSE.2017.2764464}

\bibitem[{Stufft(2015)}]{pep503}
Stufft D (2015) {PEP 503 -- Simple repository API}.
  \url{https://peps.python.org/pep-0503/}

\bibitem[{{uv}(2026)}]{uv2026}
{uv} (2026) {uv, version 0.13.7}. \url{https://github.com/astral-sh/uv}

\bibitem[{Wu et~al.(2024)Wu, Song, Huang, Chen, and Peng}]{wu2024affectedlibs}
Wu S, Song W, Huang K, Chen B, Peng X (2024) Identifying affected libraries and
  their ecosystems for open source software vulnerabilities. In: Proceedings of
  the 46th International Conference on Software Engineering (ICSE), pp 1--12,
  \doi{10.1145/3597503.3639582}

\bibitem[{Zhao et~al.(2023)Zhao, Chen, Xu, Liu, Zhang, Wu, Sun, and
  Liu}]{zhao2023sca}
Zhao L, Chen S, Xu Z, Liu C, Zhang L, Wu J, Sun J, Liu Y (2023) Software
  composition analysis for vulnerability detection: An empirical study on
  {Java} projects. In: Proceedings of the 31st ACM Joint European Software
  Engineering Conference and Symposium on the Foundations of Software
  Engineering (ESEC/FSE), pp 960--972, \doi{10.1145/3611643.3616299}

\end{thebibliography}

\end{document}